\documentclass{article}
\usepackage{style/paperstyle}

\usepackage{times}
\usepackage{soul}
\usepackage{url}
\usepackage[hidelinks]{hyperref}
\usepackage[utf8]{inputenc}
\usepackage[small]{caption}
\usepackage{graphicx}
\usepackage{amsmath}
\usepackage{amssymb}
\usepackage{amsthm}
\usepackage{booktabs}
\usepackage{array}
\newcolumntype{L}[1]{>{\raggedright\arraybackslash}p{#1}}
\usepackage{multirow}
\usepackage[ruled,linesnumbered,noline,noend]{algorithm2e}
\SetAlgoNoLine\SetAlgoNoEnd\DontPrintSemicolon\SetInd{0.4em}{0.8em}
\usepackage{xcolor}
\usepackage{tikz}
\usepackage{pgfplots}
\pgfplotsset{compat=1.17}
\usepgfplotslibrary{groupplots}
\usetikzlibrary{arrows.meta,positioning,calc,decorations.pathreplacing}

\makeatletter
\renewcommand\section{\@startsection{section}{1}{\z@}{-10pt plus -1pt minus -2pt}{4pt plus 0.5pt minus 1pt}{\Large\bf\raggedright}}
\renewcommand\paragraph{\@startsection{paragraph}{4}{\z@}{-3pt plus -0.5pt}{-1em}{\normalsize\bf}}
\makeatother
\newtheorem{theorem}{Theorem}
\newtheorem{lemma}[theorem]{Lemma}

\newtheorem*{lemmarestated}{Lemma~\ref{lem:connected}}

\newcommand{\todo}[1]{}
\newcommand{\draftnote}[1]{}

\newcommand{\F}{\mathbb{F}}
\newcommand{\FF}{\F_2}
\newcommand{\Z}{\mathbb{Z}}

\newcommand{\GF}[1]{\mathrm{GF}(#1)}
\newcommand{\rk}{\operatorname{R}}
\newcommand{\mm}[3]{\langle #1,#2,#3\rangle}
\newcommand{\tensor}{\otimes}

\newcommand{\Supp}[1]{Appendix~\ref{#1}}
\newcommand{\suppp}[1]{Appendix~\ref{#1}}
\newcommand{\psec}[2]{Section~\ref{#1}}
\newcommand{\sref}[1]{Appendix~\ref{#1}}
\DeclareRobustCommand{\citet}[1]{\citeauthor{#1}~\shortcite{#1}}

\title{Flip Graphs in Higher Dimensions:\\ Searching for One-Step Multiplication Algorithms}

\author{
    Daniel Koyfman
    \affiliations
    Ben-Gurion University of the Negev
    \emails
    koyfdan@post.bgu.ac.il
}

\begin{document}

\maketitle

\begin{abstract}
Random walks on flip graphs have found several of the best known algorithms for matrix multiplication, but only for products of two inputs.
To our knowledge, we are the first to take flip graphs to products of several inputs computed in one step, such as $abc$, which are tensors of any order.
We cast the search for such algorithms as graph search: a state is a correct algorithm, a move rewrites two multiplications without changing the result, and the goal is an algorithm with few multiplications, reached in few moves.
We give the exact condition for every move at any order and prove that the moves connect all algorithms for every concise tensor in which three positions have dimension at least 2.
Walks run by a GPU engine for tensors of order up to 8 give the best known one-step algorithms over $\GF2$ for 43 products.
Six of them use fewer multiplications than the best algorithms that multiply two inputs at a time, for example 14 instead of 16 for $abc\bmod x^4$.
Four are proven optimal, and fourteen hold over $\Z$.

\end{abstract}

\section{Introduction}
\label{sec:intro}

Multiplying two $2\times2$ matrices the textbook way takes 8 multiplications of entries, and \citet{strassen1969} showed that 7 are enough.
Multiplying two linear polynomials takes 4 multiplications of coefficients, and \citet{karatsuba1962} need only 3.
Both savings compound when the algorithm is applied recursively to blocks, and both are the smallest cases of a question that is open for almost every size: how few multiplications does a given product need?

Finding such algorithms is a search problem, and a hard one.
An algorithm with $r$ multiplications is a list of $r$ \emph{terms}, each a few bit strings (Section~\ref{sec:primer}), and it is correct if and only if a system of polynomial equations holds.
SAT solvers search all lists, almost all of them wrong~\cite{heule2019local}, and AlphaTensor learned where to look~\cite{fawzi2022alphatensor}.
\emph{Flip graphs}~\cite{kauers2023flip} take another route: their vertices are the correct algorithms, and a search starts from one of them, such as the textbook algorithm, and never leaves them.
The basic edge, a \emph{flip}, rewrites two multiplications that share a part, for example both multiply by $a_{11}$, so that the result stays the same.
Flips keep the number of multiplications, but when they make two multiplications agree in all parts but one, the two merge and the algorithm gets one multiplication shorter.
Random walks on this graph~\cite{kauers2023flip,arai2024adaptive} hold the records for $5\times5$ to $7\times7$ matrices over $\GF2$~\cite{moosbauer2025symmetry,medley2026gpu}.

All of this work multiplies \emph{two} inputs.
Many computations multiply more: three polynomials $abc$, a chain of matrices $ABC$, a cyclic product of five matrices.
Such a product can be computed two inputs at a time, or in \emph{one step}, where every multiplication takes one sum from each input.
This is the multi-dimensional version of the matrix multiplication problem: a product of $K-1$ inputs is a table with $K$ indices, a tensor of \emph{order} $K$.

One step pays off where every multiplication is expensive and every sequential step more so.
Over $\GF2$ addition is XOR and multiplication is AND, so an algorithm is a circuit.
In secure computation XOR gates are almost free and AND gates cost communication~\cite{kolesnikov2008freexor,schneider2013gmw,goudarzi2016masking}, and in secret-sharing protocols every layer of AND gates costs a round of messages.
Two inputs at a time, $abc$ takes two such rounds, first $ab$ and then $(ab)c$.
ABY2.0~\cite{patra2021aby2} has AND gates with three and four inputs that cost one round and two bits online, as a two-input gate does.
With them a one-step scheme needs a single round: for $abc\bmod x^4$ our scheme has 14 multiplications, against 16 two-input ones in two rounds.
The price is paid in a setup before the inputs are known, where a three-input gate costs as much as four two-input ones~\cite[Table~1]{patra2021aby2}, so one step pays off when each round is a round trip over a wide-area network.
One step also has a property that two at a time lacks: its multiplications are independent, so they run in parallel, and an error or a lost result in one of them changes a fixed set of outputs and is never multiplied by later operands.
The products also occur elsewhere: a full product of three or four polynomials is the product of as many elements of $\GF{2^n}$, as in three-operand multipliers~\cite{lee2014tom}, and products of polynomials in two variables are multi-input versions of the two-dimensional convolutions of neural networks~\cite{lavin2016fast}.
For theory, the rank of a tensor of order $K$ is the size of the smallest sum of products of $K-1$ linear forms~\cite{raz2013}, and cyclic products of matrices are the tensors of cycle graphs, relatives of matrix multiplication~\cite{christandl2019surgery}; for small sizes almost nothing is known.
For search, they turn the one benchmark of matrix multiplication into a family with exact checks, in which the number of inputs sets the difficulty.

This paper takes flip graphs to any order.
To our knowledge it is the first flip-graph search on tensors of order above three.
We give the exact condition for every move at any order, including the \emph{plus moves} that lengthen a scheme by one to $K-2$ terms, and we prove that these moves connect all schemes of every concise tensor in which three positions have dimension at least 2 (Section~\ref{sec:theory}), which extends order-three results for square matrices and cubic phase polynomials~\cite{arai2024adaptive,medley2026gpu,khoruzhii2026gates}.
Connectivity needs the largest plus move, since some schemes allow no other move.
At the same time moves get scarce: in our best schemes of order above three fewer than 2\% of the pairs of terms can be flipped.
A random walk that makes plus moves of several sizes and returns to its best scheme, run by a CUDA engine on any tensor of order 3 to 8 (Section~\ref{sec:setup}), gives the best known one-step algorithms for 43 products: full, truncated and two-variable products of three to seven polynomials, and chains of t-arrays, matrices whose entries are short polynomials.
Six of our schemes use fewer multiplications than the best algorithms that multiply two inputs at a time, and on truncated and two-variable products walks from the textbook algorithms cut them by up to 51\%, for example from 252 to 126 terms for $abcde\bmod x^6$.
SAT and a short argument settle four ranks, fourteen schemes lift to the integers, and every scheme is checked exactly.

\section{Multiplying with Fewer Multiplications}
\label{sec:primer}

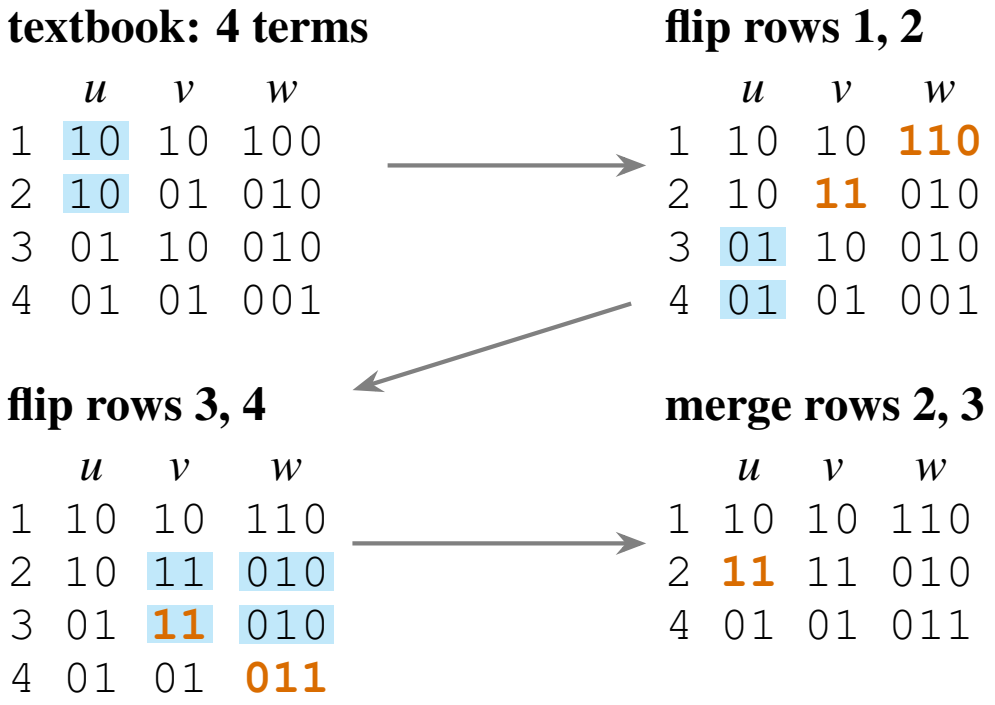
\begin{figure}[t]
\centering
\newcommand{\kch}[1]{\textcolor{orange!85!black}{\textbf{#1}}}
\newcommand{\ksh}[1]{{\setlength{\fboxsep}{0.8pt}\colorbox{cyan!22}{#1}}}
\newcommand{\kpanel}[2]{\begin{tabular}[t]{@{}l@{}}\small\bfseries #1\\[1pt]
  \ttfamily\small\begin{tabular}{@{}r@{\hspace{5pt}}c@{\hspace{5pt}}c@{\hspace{5pt}}c@{}}
  & \normalfont\small\itshape u & \normalfont\small\itshape v & \normalfont\small\itshape w\\ #2\end{tabular}\end{tabular}}
\begin{tikzpicture}[ar/.style={-{Stealth[length=2mm]},thick,gray}]
  \node[anchor=north west] (A) at (0,0) {\kpanel{textbook: 4 terms}{
    1 & \ksh{10} & 10 & 100\\ 2 & \ksh{10} & 01 & 010\\ 3 & 01 & 10 & 010\\ 4 & 01 & 01 & 001}};
  \node[anchor=north west] (B) at (4.35,0) {\kpanel{flip rows 1, 2}{
    1 & 10 & 10 & \kch{110}\\ 2 & 10 & \kch{11} & 010\\ 3 & \ksh{01} & 10 & 010\\ 4 & \ksh{01} & 01 & 001}};
  \node[anchor=north west] (C) at (0,-2.5) {\kpanel{flip rows 3, 4}{
    1 & 10 & 10 & 110\\ 2 & 10 & \ksh{11} & \ksh{010}\\ 3 & 01 & \ksh{\kch{11}} & \ksh{010}\\ 4 & 01 & 01 & \kch{011}}};
  \node[anchor=north west] (D) at (4.35,-2.5) {\kpanel{merge rows 2, 3}{
    1 & 10 & 10 & 110\\ 2 & \kch{11} & 11 & 010\\ 4 & 01 & 01 & 011}};
  \draw[ar] (A.east) -- (B.west);
  \draw[ar] ([xshift=-1mm,yshift=3mm]B.south west) -- ([yshift=-2mm]C.north east);
  \draw[ar] (C.east) -- (C.east -| D.west);
\end{tikzpicture}
\caption{A walk from the textbook scheme for $(a_0+a_1x)(b_0+b_1x)$ to Karatsuba's scheme.
Each row is a term $u\tensor v\tensor w$ (Section~\ref{sec:primer}).
Shaded: the factors that two rows share, which allow the next step (flip or merge).
Orange: the bits that the step into the panel changed.}
\label{fig:karatsuba-walk}
\end{figure}

\paragraph{Strassen's seven products.}
Let $C=AB$ for $2\times2$ matrices.
The textbook rule computes each entry from two products, $c_{11}=a_{11}b_{11}+a_{12}b_{21}$, $c_{12}=a_{11}b_{12}+a_{12}b_{22}$ and so on, eight products of entries in all.
\citet{strassen1969} first forms sums of entries and multiplies those:
\begin{equation*}
\begin{array}{@{}l@{\quad}l@{}}
m_1=(a_{11}+a_{22})(b_{11}+b_{22}) & m_5=(a_{11}+a_{12})\,b_{22}\\
m_2=(a_{21}+a_{22})\,b_{11} & m_6=(a_{21}+a_{11})(b_{11}+b_{12})\\
m_3=a_{11}\,(b_{12}+b_{22}) & m_7=(a_{12}+a_{22})(b_{21}+b_{22})\\
m_4=a_{22}\,(b_{21}+b_{11}) &
\end{array}
\end{equation*}
and then $c_{11}=m_1+m_4+m_5+m_7$, $c_{12}=m_3+m_5$, $c_{21}=m_2+m_4$ and $c_{22}=m_1+m_2+m_3+m_6$.
We wrote the scheme over $\FF=\GF2$, where $1+1=0$, so Strassen's minus signs are plus signs.
To see why it works, expand one output: $c_{12}=m_3+m_5=a_{11}b_{12}+a_{11}b_{22}+a_{11}b_{22}+a_{12}b_{22}$.
The unwanted product $a_{11}b_{22}$ appears twice and cancels, and $a_{11}b_{12}+a_{12}b_{22}$ remains.
Every such algorithm works this way: products of sums create unwanted products of entries, and the output sums are chosen so that each unwanted one appears an even number of times.
Applied to blocks, the saving repeats at every level and gives $n^{\log_27}\approx n^{2.81}$ instead of $n^3$ multiplications for $n\times n$ matrices.

\paragraph{Karatsuba's three products.}
The product of two linear polynomials is $(a_0+a_1x)(b_0+b_1x)=a_0b_0+(a_0b_1+a_1b_0)\,x+a_1b_1\,x^2$, four products.
\citet{karatsuba1962} compute $m_1=a_0b_0$, $m_2=a_1b_1$ and $m_3=(a_0+a_1)(b_0+b_1)$.
The middle coefficient is $m_1+m_2+m_3$ over $\FF$: the expansion of $m_3$ contains $a_0b_0$ and $a_1b_1$, and adding $m_1$ and $m_2$ cancels them.

\paragraph{Polynomials over {\boldmath$\GF2$}.}
A polynomial with coefficients in $\FF$ is a bit string, $a_0+a_1x+\dots+a_{n-1}x^{n-1}$ being the bits $a_0\dots a_{n-1}$.
Their sum is the XOR of the strings, and their product a multiplication without carries.
Besides the full product we use the \emph{truncated product} $ab\bmod x^N$, the first $N$ coefficients of $ab$.
For $N=2$ the outputs are $c_0=a_0b_0$ and $c_1=a_0b_1+a_1b_0$. Although $a_1b_1$ is not an output, three products are still needed.

\paragraph{An algorithm as a list of bit strings.}
In both examples one multiplication does three things: it adds up some entries of the first input, adds up some entries of the second, and sends the product to some outputs.
Over $\FF$ each of the three is a choice of a subset, hence a bit string.
We write a multiplication as a \emph{term} $u\tensor v\tensor w$ and call $u$, $v$, $w$ its \emph{factors}.
With the entries ordered $a_{11},a_{12},a_{21},a_{22}$ (and likewise for $B$ and $C$), Strassen's $m_5=(a_{11}+a_{12})\,b_{22}$, which is added to $c_{11}$ and $c_{12}$, is the term \texttt{1100}\,$\tensor$\,\texttt{0001}\,$\tensor$\,\texttt{1100}.
A list of terms is a \emph{scheme}, and the number of terms is its \emph{length}.
Figure~\ref{fig:karatsuba-walk} shows Karatsuba's scheme in this form.

\paragraph{Correctness.}
Describe the product by a 0/1 table $T$, its \emph{tensor}: $T[i,j,k]=1$ iff the product $a_ib_j$ is a summand of output $c_k$.
Term $l$ contributes $a_ib_j$ to $c_k$ exactly when $u_l[i]=v_l[j]=w_l[k]=1$.
So a scheme of $r$ terms is correct iff, for every cell $(i,j,k)$, the number of terms that contribute has the right parity:
\begin{equation}
\label{eq:brent}
\textstyle\sum_{l=1}^{r} u_l[i]\, v_l[j]\, w_l[k] \equiv T[i,j,k]\pmod 2 .
\end{equation}
These are the \emph{Brent equations}~\cite{brent1970}. For $2\times2$ matrices they are 64 equations in the $7\cdot12=84$ bits of a scheme with seven terms.

The same condition reads more simply with tables.
A term $u\tensor v\tensor w$ is itself a 0/1 table, with a 1 in cell $(i,j,k)$ exactly when $u[i]=v[j]=w[k]=1$, and a sum of terms is the cellwise XOR of their tables.
So~(\ref{eq:brent}) says that the terms of a correct scheme add up to $T$: $T=\sum_l u_l\tensor v_l\tensor w_l$.
Like a product of numbers, $\tensor$ distributes over $+$ in each position, for example $u\tensor(v+v')\tensor w=u\tensor v\tensor w+u\tensor v'\tensor w$, since $u[i]\,(v[j]+v'[j])\,w[k]=u[i]v[j]w[k]+u[i]v'[j]w[k]$ in every cell.
Every rewriting rule in this paper is an instance of this rule together with $x+x=0$.

The \emph{textbook scheme} has one term per cell of $T$ that holds a 1 (a \emph{1-cell}) and is always correct.
The smallest length for which a correct scheme exists is the \emph{rank} $\rk(T)$~\cite{bcs1997}. It is 7 for $2\times2$ matrices and 3 for two linear polynomials. For $3\times3$ and $4\times4$ matrices the rank is unknown, and the best known schemes have 23~\cite{laderman1976} and, over $\FF$, 47 terms~\cite{fawzi2022alphatensor}.

\textbf{Lower bounds.}
A \emph{flattening} writes $T$ as a matrix, with some indices for the rows and the others for the columns; a term becomes a matrix of \emph{matrix rank} one, so $\rk(T)$ is at least the matrix rank of every flattening.
A \emph{restriction} fixes some input entries and turns every scheme for $T$ into one, no longer, for a smaller product.

\textbf{Building schemes from smaller ones.}
The \emph{Kronecker product} of schemes of lengths $r$ and $r'$ for $T$ and $T'$ is a scheme of length $rr'$ for $T\tensor T'$, and this is how Strassen's scheme multiplies large matrices.
For polynomials the standard construction uses the \emph{Chinese remainder theorem}~\cite{fanhasan2007,cenk2009crt}: a product is determined by its remainders modulo polynomials without common factors, and each remainder is a small product with its own scheme.
Modulo $x^d$ the small product is a truncated product, and modulo an irreducible polynomial of degree $d$ it is the multiplication of the field $\GF{2^d}$.
Karatsuba's scheme is the smallest case: $m_1$ and $m_3$ are the product modulo $x$ and modulo $x+1$, and $m_2$ is its top coefficient.

\section{Flip Graphs as Graph Search}
\label{sec:flipsearch}

\textbf{The graph.}
Fix a tensor $T$.
The \emph{flip graph}~\cite{kauers2023flip} has a vertex for every correct scheme for $T$, and an edge for every \emph{move}: a rewriting of one or two terms by an identity between sums of terms.
A move leaves the sum of all terms equal to $T$, so every scheme on a path is a working algorithm and a search never has to repair a wrong one.
As a search problem, a \emph{state} is a correct scheme for $T$, and the \emph{start} state is free: the textbook scheme is always available.
The \emph{goal} is a state of minimum length, reached with as few moves as possible: every move is an action of cost one.
Four types of moves lead from state to state.\\
\textbf{Flip.} Two terms that share a factor, here the first, are rewritten in two steps.
First add the term $u\tensor v'\tensor w$ twice between them, which changes nothing since $x+x=0$.
Then combine the four terms in pairs by the distributive rule, the first pair along $u$ and $w$, the second along $u$ and $v'$:
\begin{align*}
&\medmuskip=3mu (u\tensor v\tensor w+u\tensor v'\tensor w)+(u\tensor v'\tensor w+u\tensor v'\tensor w')\\
&\qquad=u\tensor(v+v')\tensor w+u\tensor v'\tensor(w+w').
\end{align*}
So the first term now also multiplies by $v'$, and the second also adds its product to the outputs in $w$.
In Figure~\ref{fig:karatsuba-walk}, rows 2 and 1 of the textbook scheme are the two terms, with $u=\texttt{10}$ ($a_0$), $v=\texttt{01}$ ($b_1$), $w=\texttt{010}$ ($c_1$), $v'=\texttt{10}$ ($b_0$) and $w'=\texttt{100}$ ($c_0$).
The added term is $a_0b_0$ for $c_1$, and the pairs give $a_0(b_0+b_1)$ for $c_1$ (row 2) and $a_0b_0$ for $c_0$ and $c_1$ (row 1).
A flip keeps the length.
Its use is that after some flips two terms may agree in two factors.\\
\textbf{Reduction.} Two terms that share two factors merge into one, $u\tensor v\tensor w+u\tensor v\tensor w'=u\tensor v\tensor(w+w')$.
After the second flip in Figure~\ref{fig:karatsuba-walk}, rows 2 and 3 share $v$ and $w$ and merge into Karatsuba's $(a_0+a_1)(b_0+b_1)$.\\
\textbf{Cancellation.} Two equal terms cancel, since $1+1=0$. Reductions and cancellations are the \emph{merges}, the only moves that shorten a scheme.\\
\textbf{Plus move~\cite{arai2024adaptive}.} A flip needs two terms that share a factor, and some schemes have none.
A plus move first \emph{splits} a term, a reduction read backwards: $u\tensor v\tensor w=u'\tensor v\tensor w+(u+u')\tensor v\tensor w$, where $u'$ is the first factor of another term $u'\tensor v'\tensor w'$.
The new term $u'\tensor v\tensor w$ shares $u'$ with that term, and the move flips the two.
The length grows by one, and the scheme reached may allow flips that the old one did not.

A walk on the graph flips random pairs, merges whenever it can, and makes a plus move when it is stuck.
Figure~\ref{fig:karatsuba-walk} is a complete search of this kind: two flips and one reduction lead from the textbook scheme to Karatsuba's.\\
\textbf{Structure of the state space.}
Three properties set flip graphs apart from usual search benchmarks.

\emph{It is huge, and the states cannot be listed.}
A scheme of 47 terms for $4\times4$ matrices is one of $2^{2256}\approx10^{679}$ bit strings, the space a SAT solver searches.
The flip graph keeps only the correct ones, still beyond enumeration: the symmetries of the product~\cite{degroote1978a}, such as replacing $A$ by $AX$ and $B$ by $X^{-1}B$, turn one such scheme into up to $4.9\cdot10^{13}$ equivalent ones.
There is no goal test, since the rank is unknown, so a search reports the best state it saw.

\emph{The branching factor collapses near good states.}
Two terms can be flipped only if they share a factor.
In the textbook schemes for $2\times2$, $3\times3$ and $4\times4$ matrices 43\%, 23\% and 14\% of all pairs of terms do.
In the best known schemes almost none do: no pair in Strassen's scheme or in a 47-term $4\times4$ scheme, and 16 and 17 pairs in 93- and 153-term schemes for $5\times5$ and $6\times6$.
A walk that reaches a good scheme by flips and reductions alone is therefore stuck there.
Strassen's scheme is such a dead end, as are its 35 images under the symmetries of the product (a random search found these 36 isolated schemes of length 7 and no others).
So flips and merges do not even connect the optimal schemes of $2\times2$ matrices, and the plus move does.

\emph{Almost all moves are sideways.}
A flip changes the scheme but not its length, so the graph consists of wide \emph{plateaus} of equal length joined by rare reductions.
We measured this with 20 walks of $3\cdot10^8$ steps each (Algorithm~\ref{alg:walk} of Section~\ref{sec:theory}, with plateau threshold $P=1000$ and climb budget $B=4$) on four targets: $3\times3$ and $4\times4$ matrices and the full products of two polynomials with 7 and 8 coefficients.
The median walk saw $2.6\cdot10^3$ to $3\cdot10^5$ distinct schemes of its best length.
Of the improvements, 66\% to 93\% came after a climb above the previous best.
In the vocabulary of local search~\cite{hoos2004sls} the plus move is the uphill move, and the control questions are the classical ones: when to leave a plateau, how far to climb, and where to return.\\
\textbf{Hidden reductions.}
Terms can sometimes be replaced by fewer although no two share two factors.
Take the terms that share one factor $s$, a \emph{fiber} $s\tensor x_1\tensor y_1+s\tensor x_2\tensor y_2+\cdots$.
If, say, $y_3=y_1+y_2$, the distributive rule turns the first three terms into $s\tensor(x_1+x_3)\tensor y_1+s\tensor(x_2+x_3)\tensor y_2$, two terms.
In general a fiber has a shorter form exactly when some nonempty subset of the $x_l$, or of the $y_l$, XORs to zero.
Flips inside the fiber reach every rewriting of the same length, so this is the only obstacle~\cite{kauers2023flip,medley2026gpu}.
We call this test, a Gaussian elimination, a \emph{fold} and run it after every reduction.\\
\textbf{Earlier searches.}
\citet{kauers2023flip} introduced flip graphs, \citet{arai2024adaptive} added the plus move, and later work added symmetry~\cite{moosbauer2025symmetry}, moves between matrix formats~\cite{kauerswood2025meta}, walkers that share improvements~\cite{perminov2026framework} and GPUs~\cite{medley2026gpu}.
All these searches decompose tensors of order three: matrix multiplication, polynomial multiplication~\cite{chen2025poly} and cubic phase polynomials~\cite{khoruzhii2026gates}.

\section{Products of Several Inputs}
\label{sec:motivation}

\textbf{One step instead of two at a time.}
Several operands, such as three polynomials $abc$, are usually multiplied two at a time, first $d=ab$ and then $dc$.
A \emph{one-step} scheme multiplies one sum from \emph{every} operand inside each term.
For three polynomials a term multiplies a sum of the $a_i$, a sum of the $b_j$ and a sum of the $c_l$ and adds the product to some outputs.
So it has four factors, $u\tensor v\tensor z\tensor w$, and the table $T$ has four indices.
In general, a product of $K-1$ operands has terms with $K$ factors and a tensor of \emph{order} $K$, and matrices and two polynomials are the case $K=3$.
The Brent equations~(\ref{eq:brent}) keep their form, with $K$ bits multiplied in each summand, and everything in Section~\ref{sec:primer} carries over: a term is $K$ bit strings and the rank is the smallest number of terms.\\
\textbf{Our metric.}
We count terms: a term with $K$ factors is one multi-input AND gate, or $K-2$ two-input AND gates in an ordinary circuit.
Composing two-input schemes with $r_1$ and $r_2$ products gives a one-step scheme with $r_1r_2$ terms, and beside each result we report the \emph{pairwise} count: the two-input multiplications to multiply the inputs two at a time.\\
\textbf{Targets.}
We use six kinds of products, each for a reason.
For three inputs $a,b,c$ and the output $d$ the tensor has four indices, and $T[i,j,l,t]=1$ iff the product $a_ib_jc_l$ is a summand of $d_t$.
The number of 1-cells is the length of the textbook scheme.
(i)~\emph{Full products of several polynomials}, $abc$ and its versions with up to five inputs: every input has $N$ coefficients, and all coefficients of the product are kept, $3N-2$ for $abc$.
So $T[i,j,l,t]=1$ iff $i+j+l=t$, in $N^3$ cells.
They are the only ones of our products with published one-step schemes for small sizes~\cite{lee2014tom}.
(ii)~\emph{Truncated products} $abc\bmod x^N$, with up to seven inputs, keep only the coefficients of $1,x,\dots,x^{N-1}$: $T[i,j,l,t]=1$ iff $i+j+l=t$ and $t<N$, in $\binom{N+2}{3}$ cells.
(iii)~\emph{Polynomials in two variables}, multiplied as usual and then cut off.
Every index is now a pair of exponents, and the cell of $a_{ij}$, $b_{i'j'}$, $c_{i''j''}$ and $d_{st}$ holds a 1 iff $i+i'+i''=s$ and $j+j'+j''=t$.
In $\FF[x,y]/(x^p,y^q)$ only the outputs with $s<p$ and $t<q$ are kept, which leaves $\binom{p+2}{3}\binom{q+2}{3}$ cells, and in $\FF[x,y]/(x,y)^d$ those with $s+t<d$, which leaves $\binom{d+5}{6}$.
They test whether the gains depend on the one-variable structure of~(i) and~(ii).
(iv)~\emph{Chains of t-arrays.}
The \emph{t-product} (tensor--tensor product) of \citet{kilmer2011} multiplies arrays whose entries are \emph{tubes}, vectors of length $m$.
Tubes are multiplied as polynomials in which $x^m$ wraps around to 1. For $m=2$, $(a_0+a_1x)(b_0+b_1x)=(a_0b_0+a_1b_1)+(a_0b_1+a_1b_0)\,x$.
Nothing is truncated: $ab\bmod x^2$ drops $a_1b_1$; a tube returns it to the constant coefficient.
A \emph{t-array} is an $n\times n$ matrix of tubes, that is, an $n\times n\times m$ array of bits.
The t-product $A\ast B$ of two t-arrays is their matrix product with entries multiplied as tubes, and $A\ast B\ast C$ is the product of three in one step.
An index is now a position in the array together with a coefficient of the tube: the cell of $A_{st}[\alpha]$, $B_{tu}[\beta]$, $C_{uq}[\gamma]$ and $D_{sq}[\delta]$ holds a 1 iff $\alpha+\beta+\gamma\equiv\delta\pmod m$, in $n^4m^3$ cells.
We use $m=2$, and $m=4$ in one case.
These are our products that do not commute, and for ordinary matrices the textbook scheme of the chain of three is provably optimal.
(v)~\emph{Products of single tubes}, the case $n=1$ of~(iv): $k=3$ or $4$ tubes with $m=2$, that is, elements of $\FF[x]/(x^2+1)$, multiplied together.
Over $\FF$, $x^2+1=(x+1)^2$, so this ring is $\FF[y]/(y^2)$ with $y=x+1$, and a tube product is a truncated product modulo $y^2$.
Tube products build every t-array product and are small enough to settle their rank exactly, $k+1$ (Section~\ref{sec:results}), so they show whether the walks reach the optimum.
Two at a time they take $3(k-1)$ multiplications.
(vi)~\emph{Cyclic products} $\mathrm{tr}(A_1\cdots A_k)$ of ordinary matrices: the sum of the diagonal entries of the product of $k$ matrices.
The trace has no output factor, so its tensor has order $k$: it holds a 1 in the cell of $a^{(1)}_{i_1i_2},a^{(2)}_{i_2i_3},\dots,a^{(k)}_{i_ki_1}$ for every choice of $i_1,\dots,i_k$, in $n^k$ cells.
Their ranks are known or bounded~\cite{christandl2019surgery}, so they check the engine.
For $K-1$ polynomials, $T[i_1,\dots,i_{K-1},t]=1$ iff $i_1+\dots+i_{K-1}=t$, with $t<N$ for the truncated product: $\binom{N+K-2}{K-1}$ cells, against $N^{K-1}$ for the full product.

\section{Flip Graphs for Several Inputs}
\label{sec:theory}

We now take the flip graph from order three to any order $K$.
A term has $K$ factors, written $(f_1,\dots,f_K)$: one sum for each of the $K-1$ inputs and the set of outputs.\\
\textbf{Moves at order $K$.}
Every move of Section~\ref{sec:flipsearch} changes two terms in at most two positions and carries the other factors along unchanged, so the two terms must agree there.
For $K=4$, the terms $(u,v,z,w)$ and $(u,v,z',w')$ flip to $(u,v,z+z',w)$ and $(u,v,z',w+w')$: the identity is the one for order three with the extra shared factor attached.
Take two order-4 terms that share nothing. One split, $u=u'+(u+u')$, gives a part that shares only $u'$ with the other term.
A second split of that part, $v=v'+(v+v')$, gives $(u',v',z,w)$, which can be flipped with $(u',v',z',w')$.
Each split adds one term, and $m$ splits in a row followed by a flip are a \emph{plus-$m$ move}.
Two terms that share exactly $s$ factors differ in $K-s$ positions, so they allow plus moves of exactly one size, $m=K-2-s$.
Its splits use any $m$ of the positions where they differ, in any order, and the flip uses the other two.

\begin{figure}[t]
\centering
\resizebox{\columnwidth}{!}{%
\begin{tikzpicture}[x=1cm,y=0.5cm,
  on/.style={circle,fill=teal!70!black,inner sep=0pt,minimum size=5pt},
  off/.style={circle,draw=gray,inner sep=0pt,minimum size=5pt},
  lab/.style={font=\scriptsize}]
  \foreach \c/\name/\d in {0/cancel/{$-2$},1/reduce/{$-1$},2/flip/{$\pm0$},3/plus-1/{$+1$},4/plus-2/{$+2$},5/plus-3/{$+3$}} {
    \node[lab,font=\scriptsize\bfseries] at (1.6*\c+1.6,3.3) {\name};
    \node[lab] at (1.6*\c+1.6,2.75) {\d};
  }
  \foreach \K/\y in {3/2,4/1,5/0} {
    \node[lab,anchor=east] at (0.6,\y) {$K=\K$};
    \foreach \c in {0,...,5} {
      \pgfmathtruncatemacro{\shared}{\K-\c}
      \ifnum\shared<0 \else
        \foreach \i in {1,...,\K} {
          \ifnum\i>\shared \node[off] at (1.6*\c+1.6+0.22*\i-0.22*\K/2-0.11,\y) {};
          \else \node[on] at (1.6*\c+1.6+0.22*\i-0.22*\K/2-0.11,\y) {}; \fi }
      \fi }
  }
\end{tikzpicture}}
\caption{Which move two terms allow, by the number of factors they share (filled dots), for tensors of order $K=3,4,5$, and how the move changes the number of terms.}
\label{fig:moves-k}
\end{figure}
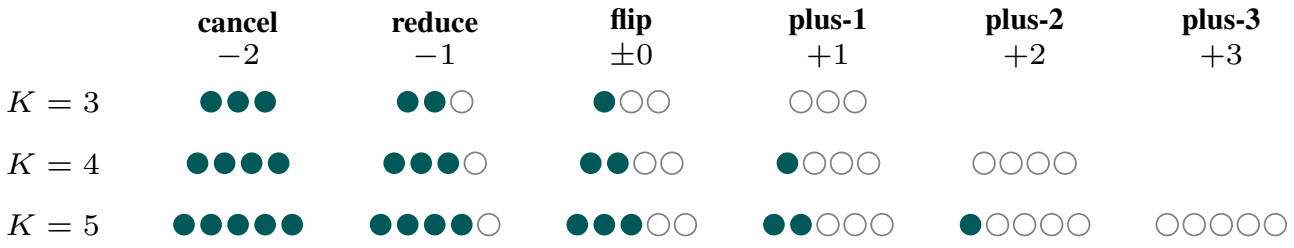

So a flip needs two terms that share $K-2$ factors, a reduction $K-1$, a cancellation $K$, and a plus-$m$ move $K-2-m$ (Figure~\ref{fig:moves-k}).
With the shared factors attached, these are the identities of Section~\ref{sec:flipsearch}.\\
\begin{table}[t]
\centering
\small
\setlength{\tabcolsep}{4pt}
\begin{tabular}{@{}r|rrrr|rrrr@{}}
\toprule
 & \multicolumn{4}{c|}{textbook scheme} & \multicolumn{4}{c}{best scheme} \\
$K$ & terms & flip & plus-1 & larger & terms & flip & plus-1 & larger \\
\midrule
3 & 15 & 57.1 & 42.9 & -- & 11 & 5.5 & 94.5 & -- \\
4 & 35 & 35.3 & 42.4 & 22.4 & 22 & 1.7 & 27.7 & 70.6 \\
5 & 70 & 23.2 & 34.8 & 42.0 & 42 & 1.4 & 11.5 & 87.1 \\
6 & 126 & 16.0 & 27.4 & 56.6 & 71 & 0.4 & 6.8 & 92.8 \\
7 & 210 & 11.5 & 21.5 & 67.0 & 113 & 0.6 & 4.2 & 95.3 \\
8 & 330 & 8.5 & 17.0 & 74.5 & 175 & 0.3 & 2.8 & 96.8 \\
\bottomrule
\end{tabular}
\caption{Share of all $r(r-1)/2$ pairs of terms of one scheme of length $r$, in percent, that allow each move (exact counts, each half-row sums to 100), for the product of $K-1$ polynomials modulo $x^5$: in the textbook scheme and in our best scheme. Larger: a plus move of size 2 or more.}
\label{tab:pairs}
\end{table}%
\textbf{Moves get scarce.}
Table~\ref{tab:pairs} counts, for the product of $K-1$ polynomials modulo $x^5$, which move each pair of terms allows.
Two things make flips scarce: the order (57\% of the pairs in the textbook scheme for two polynomials, 8.5\% for seven) and progress.
In our best schemes fewer than 2\% of pairs can be flipped above order three, and most pairs allow only a plus move of size two or more.
Still, at order 8, 52 pairs allow a flip and 432 a plus-1 move, so small moves can carry a walk (Section~\ref{sec:results}).
The fold needs no change: a fiber agrees in $K-2$ positions.\\
\textbf{The moves connect all schemes.}
For order three, flips and plus moves are known to connect all schemes of square matrix multiplication over $\FF$ (\citet{medley2026gpu}, Theorem~4.1, and \citet{arai2024adaptive}, Theorem~5.2) and of cubic phase polynomials~\cite{khoruzhii2026gates}.
We prove it at every order.
The \emph{dimension} of a position is the length of its bit strings, and $T$ is \emph{concise} if no position can do with shorter ones, that is, if $T$ written as a matrix with one row for each bit of a position has full row rank, at every position.
All our targets are concise.
\begin{lemma}[Connectivity]
\label{lem:connected}
Let $T$ be a concise tensor over $\FF$ of order $K$ in which at least three positions have dimension at least 2.
Then flips, merges and plus moves of sizes 1 to $K-2$ lead from any scheme for $T$ to any other, possibly through longer schemes.
\end{lemma}
So from every start, the textbook scheme included, the moves can reach a shortest scheme.\\
\textbf{Overview of the proof.}
Greek letters denote terms, lowercase Latin letters factors, and $p,q$ positions; $\tau_p$ is the factor of $\tau$ at $p$, and $\tau[p{:=}g]$ is $\tau$ with $\tau_p$ replaced by $g$.
A \emph{split} of $\tau$ at $p$ replaces it by $\tau[p{:=}g]$ and $\tau[p{:=}\tau_p+g]$, a reduction read backwards; it is not a move.
\Supp{sec:proofs} gives the details.\\
\textbf{(1) Splits and merges suffice.}
Splitting every factor with two or more 1-bits turns each term into single cells, and cancelling equal cells in pairs leaves the textbook scheme~$\Theta$.
So splits and merges lead from any scheme $S$ to $\Theta$, and from $\Theta$ to any $S'$ along the path from $S'$ read backwards, in which a cancellation becomes the creation of a \emph{pair}, two copies of one term.
It remains to make every split and every pair with the moves.\\
\textbf{(2) A split from a plus move.}
Call terms $\tau$ and $\sigma$ \emph{far} if they differ in at least three positions, so that a plus move joins them.
Let it start by splitting $\tau$ at $p$ into $\alpha=\tau[p{:=}\sigma_p]$ and $\beta=\tau[p{:=}\tau_p+\sigma_p]$.
Repeating its final flip undoes it, and merging the later pieces back leaves $\alpha$ and $\beta$: one split of $\tau$.
As $\beta$ is still far from $\sigma$, its split at $p$ gives $\alpha$ and $\tau$; so $\tau$ is back with two copies of $\alpha$, a pair.\\
\textbf{(3) Pairs of every term.}
The main point: the moves can add two copies of any term to any scheme~$S$; let $\mathcal R(S)$ be the set of terms for which they can.
By (2), if $\tau$ and $\sigma$ are far and each in $S$ or $\mathcal R(S)$, then (a)~$\tau[p{:=}\sigma_p]\in\mathcal R(S)$, and (b)~if $\tau\in\mathcal R(S)$, splitting one copy and merging its piece $\tau[p{:=}\sigma_p]$ with the other leaves two copies of $\tau[p{:=}\tau_p+\sigma_p]$, which is thus in $\mathcal R(S)$.
As three positions have dimension at least 2, $S$ has a far pair $\mu,\nu$ after at most one flip.
From it the rules reach every term that agrees with $\mu$ outside the positions $D$ where $\mu$ and $\nu$ differ and has the factor $\mu_q$, $\nu_q$ or $\mu_q+\nu_q$ at each $q\in D$.
As $T$ is concise, the factors of $S$ at each position span all its bit strings, and position by position the rules reach every term.\\
\textbf{(4) Every split.}
The main point: with pairs, a split is a sequence of moves: to split $\tau$ at $p$, add a pair of $\tau[p{:=}g]$ and merge $\tau$ with one copy into $\tau[p{:=}\tau_p+g]$.
So the moves can follow the path of (1).\\[3pt]
\textbf{Scope of the lemma.}
The largest plus move is needed: in the textbook scheme of the unit tensor $\sum_{l}e_l\tensor\dots\tensor e_l$ no two terms share a factor, so a plus-$(K-2)$ move is the only way out of it.
Three positions of dimension at least 2 are needed: for the $2\times2$ identity matrix, written as a tensor of dimensions $2\times2\times1$, every two terms share the last factor, so no plus move applies and no longer scheme is ever reached.
The lemma promises a path, not that a walk finds it: the path may climb far above the start, while our walk never climbs more than $B$ terms above its best scheme.
Every scheme we found that is not provably shortest allows a flip or a plus-1 move, and whether flips and plus moves of small sizes suffice is open.\\

\begin{algorithm}[t]
\caption{Plateau-guided flip walk (one walk)}
\label{alg:walk}
\small
\KwIn{scheme $S$, plateau threshold $P$, climb budget $B$, length cap $C$, flips $D$ after a plus move, step limit $L$}
reduce $S$ fully; \textsc{Fold}($S$)\;
$S^*\gets S$; $\mathit{stall}\gets 0$\;
\For{$t=1$ \KwTo $L$}{
  $\ell\gets|S|$\tcp*{length before this step}
  \uIf{$S$ has no flippable pair}{
    \lIf{$|S|\ge C$}{\Return{$S^*$}}
    \textsc{Plus}($S$, $D$); $\mathit{stall}\gets0$\;
  }
  \uElseIf{\textsc{RandomFlip}($S$) makes $S$ reducible}{
    remove zero terms; reduce; \textsc{Fold}($S$); $\mathit{stall}\gets0$\;
  }
  \uElseIf{$\mathit{stall}+1\ge P$}{
    \lIf{\textbf{not} \textsc{Fold}($S$) \textbf{and} $|S|<C$}{\textsc{Plus}($S$, $D$)}
    $\mathit{stall}\gets0$\;
  }
  \lElse{$\mathit{stall}\gets\mathit{stall}+1$}
  \If{$|S|<\ell$ \textbf{and} $|S|\le|S^*|$}{
    $S^*\gets S$\tcp*{new best, or tie refresh}
  }
  \If{$|S|>|S^*|+B$}{
    $S\gets S^*$; $\mathit{stall}\gets0$\tcp*{fall back}
  }
}
\Return{$S^*$}\;
\end{algorithm}%
\textbf{The walk.}
Algorithm~\ref{alg:walk} is one random walk, for any order; $S^*$ is the best scheme so far, and $\mathit{stall}$ counts the steps since the last reduction, plus move or return.
Without a flippable pair the walk stops at the length cap $C$ or makes a plus move (lines 5--7).
Otherwise it flips a random pair and merges and folds what became reducible (lines 8--9).
After $P$ steps without a reduction it folds or, failing that, makes a plus move (lines 10--12), as \citet{arai2024adaptive} do for matrices.
\textsc{Plus} draws a size $m$ from fixed weights, joins two terms that share $K-2-m$ factors (another size if none do), and then makes $D$ random flips, so that the next reduction does not simply undo it.
A step that shortens the scheme to at most $|S^*|$ terms replaces $S^*$ (lines 14--15), and above $|S^*|+B$ terms the walk returns to $S^*$ (lines 16--17).
An ablation of these rules on 11 CPU targets (\suppp{sec:bench}) finds that this return helps most.

\section{Engines and Setup}
\label{sec:setup}

\begin{table*}[t]
\centering
\small
\setlength{\tabcolsep}{3.5pt}
\providecommand{\bu}[1]{\underline{\textbf{#1}}}
\begin{tabular}[t]{@{}lrrrrr@{}}
\toprule
product & textbook & pairwise & start & walks & lower \\
\midrule
$abc \bmod x^4$ & 20 & 16 & 20 & \bu{14} & 10 \\
$abc \bmod x^5$ & 35 & 22 & 35 & \bu{22} & 11 \\
$abc \bmod x^6$ & 56 & 28 & 56 & \textbf{31} & 13 \\
$abc \bmod x^7$ & 84 & 36 & 84 & \textbf{43} & 16 \\
$abc \bmod x^{8}$ & 120 & 44 & 66 & \textbf{62} & 19 \\
$abc \bmod x^{9}$ & 165 & 52 & 81 & \textbf{74} & 21 \\
$abc \bmod x^{10}$ & 220 & 62 & 96 & \textbf{90} & 24 \\
$abc \bmod x^{11}$ & 286 & 72 & 111 & \textbf{103} & 27 \\
$abc \bmod x^{12}$ & 364 & 80 & 130 & \textbf{124} & 27 \\
$abc \bmod x^{13}$ & 455 & 90 & 148 & \textbf{138} & 27 \\
$abc \bmod x^{14}$ & 560 & 98 & 164 & \textbf{155} & 27 \\
$abc \bmod x^{15}$ & 680 & 108 & 183 & \textbf{175} & 29 \\
$abc \bmod x^{16}$ & 816 & 116 & 204 & \textbf{195} & 31 \\
$abcd \bmod x^4$ & 35 & 24 & 35 & \textbf{25} & 11 \\
$abcd \bmod x^5$ & 70 & 33 & 70 & \textbf{42} & 11 \\
$abcd \bmod x^6$ & 126 & 42 & 126 & \textbf{63} & 13 \\
$abcd \bmod x^7$ & 210 & 54 & 210 & \textbf{103} & 16 \\
$abcde \bmod x^4$ & 56 & 32 & 56 & \textbf{37} & 11 \\
$abcde \bmod x^5$ & 126 & 44 & 126 & \textbf{71} & 11 \\
$abcde \bmod x^6$ & 252 & 56 & 252 & \textbf{126} & 13 \\
\bottomrule
\end{tabular}\hspace{2em}%
\begin{tabular}[t]{@{}lrrrrr@{}}
\toprule
product & textbook & pairwise & start & walks & lower \\
\midrule
$abcdef \bmod x^4$ & 84 & 40 & 84 & \textbf{54} & 11 \\
$abcdef \bmod x^5$ & 210 & 55 & 210 & \textbf{113} & 11 \\
$abcdefg \bmod x^4$ & 120 & 48 & 120 & \textbf{74} & 11 \\
$abcdefg \bmod x^5$ & 330 & 66 & 330 & \textbf{175} & 11 \\
\midrule
\multicolumn{6}{@{}l}{\emph{polynomials in $x$ and $y$, cut off}}\\
$abc$, $(x^2,y^2)$ & 16 & -- & 16 & \textbf{12} & -- \\
$abcd$, $(x^2,y^2)$ & 25 & -- & 25 & \textbf{21} & -- \\
$abc$, $(x^3,y^2)$ & 40 & -- & 40 & \textbf{28} & -- \\
$abc$, $(x^3,y^3)$ & 100 & -- & 100 & \textbf{53} & -- \\
$abc$, $(x,y)^3$ & 28 & -- & 28 & \textbf{22} & -- \\
$abc$, $(x,y)^4$ & 84 & -- & 84 & \textbf{51} & -- \\
\midrule
\multicolumn{6}{@{}l}{\emph{chains of $n\times n$ t-arrays, tubes of length $m=2$}}\\
$A{\ast}B{\ast}C$, $n=2$ & 128 & 42 & 64 & \textbf{52} & 32 \\
$A{\ast}B{\ast}C$, $n=3$ & 648 & 138 & 324 & \textbf{285} & 162 \\
$A{\ast}B{\ast}C$, $n=4$ & 2048 & 282 & 832 & \textbf{820} & 512 \\
$A{\ast}B{\ast}C{\ast}D$, $n=2$ & 512 & 63 & 155 & \textbf{132} & 32 \\
$A{\ast}B{\ast}C$, $n=2$, $m=4$ & 1024 & 112 & 224 & \textbf{212} & 64 \\
\midrule
$abc$ in $\FF[x]/(x^2{+}1)$ & 8 & 6 & 8 & \bu{4}$^{\ast}$ & 4 \\
$abcd$ in $\FF[x]/(x^2{+}1)$ & 16 & 9 & 16 & \bu{5}$^{\ast}$ & 5 \\
$\mathrm{tr}(A_1\cdots A_5)$, $2\times2$ & 32 & -- & 32 & \textbf{31}$^{\ast}$ & 16 \\
\bottomrule
\end{tabular}

\caption{One-step products of order 4 to 8 on which the walks went below their start, in terms. Start: the textbook scheme or, for $abc\bmod x^N$ with $N\ge8$ and the t-array chains, a construction (\protect\suppp{sec:starts}). Pairwise: two-input multiplications with the best published schemes. Lower: a proven rank bound~\protect\cite{covanov2019,wang2026lower,alder1981} (\protect\suppp{sec:refvalues}). $^\ast$: equals the rank or the best known scheme. Bold: below the textbook scheme; underlined: at most the pairwise count.}
\label{tab:kway}
\end{table*}

\textbf{Targets, starts and checks.}
A target is a 0/1 tensor given as a list of its 1-cells, so one engine serves every product.
Walks start from the textbook scheme or from a constructed one.
An independent program checks every reported scheme on all basis inputs, a complete proof because the product is linear in each input.
The schemes and the checking program are in the ancillary files.
CPU runs use a C++ engine for orders 3 to 6, with 16 to 30 walks of up to $2\cdot10^9$ steps.\\
\textbf{The GPU design we build on.}
A scheme is a few kilobytes and a walk is a loop of bit operations on it, so a GPU can run thousands of walks at once.
\citet{medley2026gpu} do this for matrix multiplication: a walk is run by a \emph{warp}, a group of 32 threads that execute together, and the threads hold the terms of the scheme and compare them in parallel to find a partner.
Their walk makes a plus move only when no flip is found (a \emph{dead-end rule}), rewrites whole fibers by changes of basis, and reloads stalled walks from a pool of the best schemes.\\
\textbf{Our engine.}
Our CUDA engine keeps the warp-per-walk design and takes any tensor of order 3 to 8, with a term stored as $K$ words of up to 64 bits.
The partner test counts in how many positions two terms agree, so one scan serves flips, reductions and plus moves of any size.
The control is that of Algorithm~\ref{alg:walk} in place of the dead-end rule, with one difference: a step tests up to eight random terms for a partner instead of all pairs, and a step that finds none counts towards $P$ instead of making the plus move of lines 5--7.
As in the design we build on, a walk that stays above the overall best for $1.6\cdot10^6$ steps is reloaded from a pool of the best schemes, so GPU walks are not independent.
With 4096 walks on an RTX~4090 the engine makes $5\cdot10^8$ steps per second at order 4 and $3.5\cdot10^7$ at order 8.
GPU runs take one to twelve hours, with $P=1000$, $B=4$, $D=10$ and plus sizes 1, 2, 3 with weights 40, 40, 20\,\%.
Larger sizes are tried only when no smaller move applies, which happened in none of 54 runs.
To improve further, we restarted one-hour runs on every instance from its best scheme, with one plus move in ten (10\%) drawing its size uniformly from 1 to $K-2$.
They lowered four of them, among them seven polynomials modulo $x^5$ to 175 terms.
The 212 terms for tubes of length 4 come from a run with pool sharing as in \citet{perminov2026framework}.

\section{Results}
\label{sec:results}

\paragraph{One-step schemes.}
For the 35 products of Table~\ref{tab:kway} without a star we know of no shorter one-step scheme; with the eight new walk results of Table~\ref{tab:full} these are the 43 products of the introduction.
Published ones exist only for the full product of three polynomials (Table~\ref{tab:full}), where the walks match them for $N=2$, go below them for $N=3$, and for $N=4$ go below the 36 terms that their two-way split gives.
Eight schemes are at or below the pairwise count (underlined in both tables), and six new ones are strictly below.
They have 14 terms against 16 two-input multiplications for $abc\bmod x^4$ and for three polynomials with three coefficients, 9 against 12 for four linear polynomials and 17 against 19 for five.
In $\FF[x]/(x^2+1)$, which is $\FF[y]/(y^2)$ with $y=x+1$, they have 4 against 6 and 5 against 9.
The saving over the textbook scheme grows with the order, from 27\% for two polynomials modulo $x^5$ to 47\% for seven (Table~\ref{tab:pairs}).
In Table~\ref{tab:kway}, where a walk starts from a construction it goes below it, from $81\cdot4=324$ to 285 for three $3\times3$ t-arrays.
Appendices~\ref{sec:starts} and~\ref{sec:allresults} list{} the starts and the targets without a gain.

\begin{table}[t]
\centering
\small
\setlength{\tabcolsep}{3.5pt}
\begin{tabular}{@{}lrrrrrr@{}}
\toprule
product & textbook & pairwise & publ. & constr. & walks & lower \\
\midrule
$abc$, $N=2$ & 8 & 8 & 6 & -- & \underline{6} & 6 \\
$abc$, $N=3$ & 27 & 16 & 18 & -- & \underline{\textbf{14}} & 11 \\
$abc$, $N=4$ & 64 & 25 & 36 & -- & \textbf{26} & 11 \\
$abc$, $N=5$ & 125 & 35 & -- & 41 & \textbf{40} & 13 \\
$abc$, $N=6$ & 216 & 45 & -- & \textbf{54} & -- & 16 \\
$abc$, $N=7$ & 343 & 57 & -- & \textbf{69} & -- & 19 \\
$abc$, $N=8$ & 512 & 68 & -- & \textbf{86} & -- & 22 \\
$abc$, $N=9$ & 729 & 78 & -- & \textbf{105} & -- & 25 \\
\midrule
$abcd$, $N=2$ & 16 & 12 & -- & 11 & \underline{\textbf{9}} & 9 \\
$abcd$, $N=3$ & 81 & 25 & -- & 41 & \textbf{30} & 11 \\
$abcd$, $N=4$ & 256 & 40 & -- & 104 & \textbf{66} & 13 \\
$abcde$, $N=2$ & 32 & 19 & -- & 18 & \underline{\textbf{17}} & 12 \\
$abcde$, $N=3$ & 243 & 40 & -- & 95 & \textbf{66} & 12 \\
\bottomrule
\end{tabular}

\caption{Full one-step products, $N$ coefficients per input, in terms. Columns and underlining as in Table~\protect\ref{tab:kway}; pairwise is an upper bound for unequal lengths~\protect\cite{fanhasan2015survey,chen2025poly}. Publ.: \citet{lee2014tom} (36: their split). Constr.: Chinese remainder, for four and five inputs a composition (Section~\protect\ref{sec:motivation}) if shorter. Walks start from the textbook scheme or, for $abc$, $N=5$ and $abcd$, $N=4$, the construction. --: none published or built, or no walk below the construction ($N\ge6$). Lower: also the number of outputs, $k(N-1)+1$ for $k$ inputs. Bold: new best scheme.}
\label{tab:full}
\end{table}
\textbf{Full products.}
For three polynomials \citet{lee2014tom} give one-step schemes with 6 and 18 terms for $N=2,3$, and the walks find 6, 14 and 26 for $N=2,3,4$.
Cutting each input into $N$ blocks turns the product into one of three polynomials with $N$ coefficients whose coefficients are blocks, so a scheme for $N$ coefficients applies to the blocks and inside every block product, and overlapping results are added.
With the same scheme at every level, $n=N^j$ coefficients take $r^j=n^{\log_N r}$ terms, so the exponent falls from 2.585 ($N=2$, 6 terms) to 2.350 ($N=4$, 26 terms).
For larger $N$, in the Chinese-remainder construction of Section~\ref{sec:primer} each remainder is a small three-input product, for which we take walk-found schemes.
This gives 41 terms for $N=5$, from which a walk reaches 40, and 54 to 105 terms for $N=6,\dots,9$ (exponent 2.12 for $N=9$).
For four and five polynomials nothing is published, and the walks end 1.8 to 3.9 times below the textbook scheme and below our constructions.
The table also shows the price of a single step: the textbook scheme has $N^k$ terms for $k$ inputs, while the pairwise count, two inputs at a time, grows far more slowly.
Where the walks stay above the pairwise count they close at least 87\% of the gap between the two, for example with 66 terms for $abcd$, $N=4$, against 256 and 40.\\
\textbf{Exact ranks and known values.}
A SAT search shows that five terms do not suffice for the full product of three linear polynomials and eight do not for four, so the 6-term scheme of \citet{lee2014tom} and our 9-term scheme are optimal.
It also raises the lower bounds to 10 for $abc\bmod x^4$, 11 for $abcd\bmod x^4$ and 12 for five linear polynomials.
For $k$ elements of $\FF[x]/(x^2+1)$ the rank is at least $k+1$ (\suppp{par:tube-rank}), which the walks reach for $k=3,4$.
On matrices the walks only reach the best known 31 terms for the cycle of five $2\times2$ matrices~\cite{christandl2019surgery,bcz2017}.\\
\textbf{Beyond {\boldmath$\GF2$}.}
A SAT search finds signs $\pm1$ that make 14 smaller schemes, the four optimal ones among them, correct over every commutative ring (tubes with $x^2=1$).
For our scheme for $abc\bmod x^6$ no signs exist, but Hensel lifting~\cite{kauers2023flip} reaches $\Z/2^{64}$ (64-bit machine words), while most other schemes stop at $\Z/2^2$ to $\Z/2^4$.\\
\textbf{The role of the plus moves.}
Walks without plus moves stall: at orders 4 and 5 they reach a fixed target length in 0 to 12 of 20 walks on five of six products, against 17 to 20 with them.
At orders 7 and 8 (one-hour GPU runs, three seeds) walks with plus-1 moves only end at 113 and 177--179 terms.
With sizes 1 to 3 they end at 113 and 178--180, and with equal weights for all sizes at 116--118 and 180--182.
Plus-1 moves alone do not always suffice: for $abc\bmod x^6$ they reach 32 terms in 10 of 20 walks, against 17 with sizes 1 to 3.

\section{Conclusions and Future Work}
\label{sec:gains}

To our knowledge, this paper is the first to take flip-graph search beyond two inputs, to tensors of order 4 to 8.
Its walks give the best known one-step algorithms for 43 products, most of them new, and six of its schemes beat the best two-input algorithms.
The moves work at every order and provably connect all schemes of the tensors we study, and the targets and schemes invite further search.
Open: whether plus moves of small sizes suffice to reach a shortest scheme, and how high a walk must climb to reach a shorter scheme.
The fold has an untried extension above order three: terms that share all factors but two leave a matrix, where Gaussian elimination finds every saving, and terms that share all but three leave a tensor of order three, whose rank is NP-hard in general~\cite{hastad1990} but small enough for an order-three walk with the shared factors fixed.

\bibliographystyle{style/named}
\bibliography{bib/refs}

\clearpage
\appendix
\section{Terms and Notation}
\label{sec:terms}

The appendices use the terms of the paper; this section repeats each one in a line, with the section that introduces it.

\paragraph{Schemes.}
The \emph{tensor} $T$ of a product is a 0/1 table with one index per input and one for the output: a cell holds a 1, and is then a \emph{1-cell}, iff the product of those input entries is a summand of that output (\psec{sec:primer}{2}).
A \emph{term} is one multiplication, written $u\tensor v\tensor\dots\tensor w$; its \emph{factors} are bit strings, one per \emph{position}, that select the entries of each input it adds up and the outputs it is added to.
A \emph{scheme} is a list of terms whose sum is $T$, its \emph{length} is the number of terms, the \emph{rank} is the smallest length, and the \emph{textbook scheme} has one term per 1-cell (\psec{sec:primer}{2}).
The \emph{order} $K$ is the number of positions: $K-1$ inputs and the output; the trace $\mathrm{tr}(A_1\cdots A_k)$ has no output and order $k$ (\psec{sec:motivation}{4}).
A \emph{one-step} scheme takes one sum from every input in each term; the \emph{pairwise} count is the number of two-input multiplications when the inputs are multiplied two at a time with the best published schemes (\psec{sec:motivation}{4}; the rules are in \sref{sec:refvalues}).
The \emph{dimension} of a position is the length of its bit strings, and $T$ is \emph{concise} if no position can do with shorter ones: written as a matrix with one row per bit of a position, $T$ has full row rank, at every position (\psec{sec:theory}{5}; the precise form is in \sref{sec:proofs}).

\paragraph{Moves.}
A \emph{flip} rewrites two terms that agree in all positions but two and keeps the length; a \emph{reduction} merges two terms that agree in all positions but one; a \emph{cancellation} removes two equal terms; reductions and cancellations are the \emph{merges} (\psec{sec:flipsearch}{3}).
A \emph{split} replaces a term by two that agree with it except at one position, where their factors add up to its factor.
A \emph{plus-$m$ move} makes $m$ splits and then a flip; it joins two terms that differ in $m+2$ positions and adds $m$ terms (\psec{sec:theory}{5}).
A \emph{fiber} is a set of terms that agree in all positions but two, and the \emph{fold} is a Gaussian elimination that shortens a fiber whenever a shorter rewriting of it exists (\psec{sec:flipsearch}{3}).
A \emph{dead end} is a scheme in which no two terms can be flipped.

\paragraph{The walk (Algorithm 1, \psec{sec:theory}{5}).}
$S$ is the current scheme and $S^*$ the best one so far.
After $P$ steps without a reduction (the \emph{plateau threshold}) the walk folds, or makes a plus move if the fold fails.
After a plus move it makes $D$ random flips, so that the next reduction does not simply undo the move.
When $|S|>|S^*|+B$ (the \emph{climb budget}) the walk returns to $S^*$; we call this the \emph{return} (``fall back'' in Algorithm~1).
With the \emph{tie refresh}, a reduction that reaches the best length again replaces $S^*$.
No plus move is made at or above the \emph{length cap} $C$, and a walk that reaches a dead end there stops; $C$ is the larger of the textbook and start lengths on the CPU and the start length plus $B$ on the GPU.
On the GPU a walk that stays above the overall best for $1.6\cdot10^6$ steps is reloaded from a pool of the best schemes (\emph{pool reloading}, \psec{sec:setup}{6}).

\paragraph{Products (\psec{sec:motivation}{4}).}
$\mm nmp$ is the product of an $n\times m$ by an $m\times p$ matrix.
$abc\bmod x^N$ keeps the first $N$ coefficients of the product of polynomials with $N$ coefficients each; the \emph{full product} keeps all of them.
A \emph{tube} of length $m$ is a polynomial with $m$ coefficients multiplied with $x^m=1$; a \emph{t-array} is an $n\times n$ matrix of tubes, and the \emph{t-product} multiplies t-arrays as matrices, with tubes as entries; a \emph{chain} is a product of several t-arrays.
The \emph{five-cycle} is $\mathrm{tr}(A_1\cdots A_5)$ for $2\times2$ matrices.
The \emph{Kronecker product} of schemes of lengths $r$ and $r'$ for $T$ and $T'$ is a scheme of length $rr'$ for $T\tensor T'$ (\psec{sec:primer}{2}).
The \emph{Chinese-remainder construction} computes a product from its remainders modulo polynomials without common factors, each a small product with its own scheme (\psec{sec:primer}{2}); the remainder \emph{at infinity} of order $d$ is the top $d$ coefficients of the product.

\paragraph{Bounds and lifts.}
A \emph{flattening} writes $T$ as a matrix, with some indices for the rows and the others for the columns; its matrix rank is a lower bound on the rank of $T$. A \emph{restriction} fixes some input entries and turns every scheme for $T$ into one, no longer, for a smaller product (\psec{sec:primer}{2}).
A \emph{SAT bound} shows by an unsatisfiable instance that no shorter scheme exists (\sref{sec:starts}).
A \emph{lift} is a scheme with coefficients in a larger ring that reduces to a given scheme modulo 2 (\sref{sec:starts}, paragraph \emph{Lifting}).

\paragraph{Statistics (\sref{sec:bench}).}
A walk \emph{succeeds} if it reaches the target length.
A row of Table~\ref{tab:bench} compares one configuration with ours by Fisher's exact test, a pooled difference in success rate (in percentage points) is the Mantel--Haenszel estimate over the targets, its $p$-value comes from the Cochran--Mantel--Haenszel test, and Holm's correction accounts for all comparisons.

\section{Ablation of the Walk's Control}
\label{sec:bench}

This appendix measures the control rules of the walk (Algorithm~\ref{alg:walk}){} on fixed targets.
The walk returns to its best scheme $S^*$ as soon as its length exceeds $|S^*|+B$ (climb budget with return), replaces $S^*$ when a reduction reaches the best length again (tie refresh), makes a plus move after $P$ flips without a reduction, and makes $D$ random flips after a plus move.

\begin{table}[t]
\centering
\footnotesize
\setlength{\tabcolsep}{3pt}
\resizebox{\columnwidth}{!}{\providecommand{\hd}[1]{\begin{tabular}[b]{@{}c@{}}#1\end{tabular}}
\begin{tabular}{@{}lr|rr|r|rrr@{}}
\toprule
instance, target & known & \hd{plus\\only} & \hd{Arai\\restart} & \textbf{ours} & \hd{$-$fall\\back} & \hd{cap\\only} & \hd{$-$tie\\refresh} \\
\midrule
$\mm333$, 23 & 23 L & 30 & 30 & 30 & 30 & 30 & 30 \\
$\mm344$, 38 & 38 S & 25 & 30 & 30 & 19$^\ast$ & 30 & 25 \\
$\mm444$, 49 & 47 A & 30 & 29 & 26 & 30 & 29 & 26 \\
$\mm245$, 33 & 32 N & 0$^\ast$ & 9$^\ast$ & 30 & 0$^\ast$ & 0$^\ast$ & 30 \\
$\mm345$, 47 & 47 A & 0 & 0 & 5 & 0 & 0 & 5 \\
$\mm445$, 62 & 60 K & 0 & 0 & 8 & 0 & 0 & 5 \\
\midrule
$abc\bmod x^5$, 22 & 22 T & 30 & 30 & 30 & 30 & 30 & 30 \\
$abc\bmod x^6$, 32 & 31 T & 26 & 28 & 28 & 27 & 26 & 28 \\
$abc\bmod x^7$, 45 & 43 T & 29 & 30 & 26 & 29 & 28 & 17 \\
$abcd\bmod x^5$, 42 & 42 T & 21 & 20 & 19 & 15 & 15 & 21 \\
$A{\ast}B{\ast}C$, $2{\times}2$, 52 & 52 T & 1/17$^\ast$ & 10/24$^\ast$ & 30 & 0/16$^\ast$ & 21 & 24 \\
\midrule
\multicolumn{2}{@{}l|}{rows better/worse} & 3/6 & 3/4 &  & 2/7 & 2/6 & 1/4 \\
\multicolumn{2}{@{}l|}{pooled diff.\ (points)} & $-19$ & $-13$ &  & $-23$ & $-16$ & $-6$ \\
\multicolumn{2}{@{}l|}{95\% interval} & $\pm6$ & $\pm5$ &  & $\pm6$ & $\pm5$ & $\pm5$ \\
\multicolumn{2}{@{}l|}{$p$ (CMH, Holm)} & $3{\cdot}10^{-12}$ & $2{\cdot}10^{-6}$ &  & ${<}10^{-15}$ & $10^{-9}$ & 0.055 \\
\multicolumn{2}{@{}l|}{diff., matrices (6)} & $-24$ & $-17$ &  & $-28$ & $-22$ & $-4$ \\
\multicolumn{2}{@{}l|}{diff., order $K$ (5)} & $-12$ & $-7$ &  & $-16$ & $-9$ & $-9$ \\
\bottomrule
\end{tabular}
}
\caption{Walks (of 30, or of those finished within 8 hours, shown as $x/n$) that reach the target, $2\cdot10^9$ steps per walk, the same seeds in every column. Known: best known rank (L: \citet{laderman1976}; S: \citet{smirnov2013}; A: \citet{fawzi2022alphatensor}; N: \citet{novikov2025alphaevolve}, not checked over $\FF$; K: \citet{kauers2023flip}; T: best value of our long runs, see Table~\protect\ref{tab:kway}). Plus only: plateau-triggered plus moves alone, after \citet{arai2024adaptive}; Arai restart: with a restart from the walk's best after $2\cdot10^7$ steps without improvement. $-$fall back: without the return to $S^*$, the climb bounded 40 terms above the start; cap only: no plus move above $|S^*|+B$, no return; $-$tie refresh: without the tie refresh (\protect\sref{sec:terms}). $^\ast$: differs from ours by Fisher's exact test with Holm's correction~\protect\cite{holm1979} over all comparisons. Bottom: rows better/worse than ours and the Mantel--Haenszel difference in success rate~\protect\cite{mantel1959} in percentage points.}
\label{tab:bench}
\end{table}

\paragraph{Setup.}
Table~\ref{tab:bench} has 11 targets, six matrix products and five products of several inputs, from the textbook scheme (the Kronecker scheme of \sref{sec:starts} for the chain), on the CPU engine with $P=1000$, $B=4$, $D=10$.
A pilot with our own configuration set hard but reachable targets, so the targets may favour it; the parameters were fixed beforehand.
Each column changes one thing, and walk $i$ of every column starts from the same seed.

\paragraph{Climb budget and return.}
The return to the best scheme is the rule that matters most.
Without it, with the climb bounded only 40 terms above the start, the success rate drops by 23 points ($\pm6$) pooled over the targets, and no walk reaches the target on $\mm245$, $\mm345$, $\mm445$ and the chain.
\emph{Cap only} refuses plus moves above $|S^*|+B$, like the cap in the released code of \citet{perminov2026framework}~\cite{perminov2026code}, but never returns: it repairs $\mm344$ and most of the chain, fails on the same three matrix products, and stays 16 points behind ours ($\pm5$).
So the return itself, not the bound on the climb, solves these products.
The gain is concentrated: on the four polynomial targets the three variants do not differ (103, 101 and 99 of 120 walks), and on $\mm444$ and $abc\bmod x^7$ the walks without return do slightly better, so $B=4$ may be too tight there.

\paragraph{Other rules.}
Without the tie refresh the pooled rate is 6 points lower ($\pm5$; $p=0.055$ after correction).
Switching off the fold or the random flips after a plus move, or replacing the plateau rule by $P=3000$, a Luby schedule~\cite{luby1993} or a portfolio, changes it by 1 to 10 points, and none beats ours.
Plateau-triggered plus moves alone are 19 points behind, and with the restart schedule 13 points.
Two other controls (restarts from the start scheme, as \citet{kauers2023flip} but without pools; plus moves only at dead ends, as \citet{medley2026gpu} but without pool reloading) solve $\mm333$ and at most 10 of 30 walks elsewhere.

\paragraph{Control on the GPU.}
With pool reloading in place the picture changes.
On six products of orders 6 to 8, one-hour GPU runs with the return, with the cap alone and without a budget (three seeds each) ended at the same length on four products and within three terms on the other two, the return never ahead.
On the chain of three $3\times3$ t-arrays, three runs with the return were at 294 to 302 terms after 48 minutes and ended at 290 to 293 after three hours; two runs with the cap alone and restarts from the start scheme were at 318 and 322 when they were stopped after about one hour.
So on the GPU the return helps on the chain and shows no gain on the polynomial products; these comparisons have two or three seeds and are indications.

\section{Targets without a Gain}
\label{sec:allresults}

Table~\ref{tab:kway}{} lists every one-step product on which the walks went below their start.
Not every target moved.
The textbook schemes of the cyclic products of four matrices (16 terms for $2\times2$ and 81 for $3\times3$ matrices) are optimal by flattening, and the walks stay there.
The cyclic product of six $2\times2$ matrices stayed at its textbook 64 terms and that of five $3\times3$ matrices at 243.
For the cycle of five $2\times2$ matrices no run went below the known 31, and further GPU runs of 12 hours found nothing below 52, 285 and 132 for the chains of three $2\times2$, three $3\times3$ and four $2\times2$ t-arrays.
For the full product of three polynomials with six to nine coefficients, walks from the Chinese-remainder schemes (54, 69, 86 and 105 terms) found nothing shorter in three hours.

\section{Plus Moves}
\label{sec:plusmoves}

The two tables behind the paragraph on the role of the plus moves in Section~\ref{sec:results}.

\begin{table}[t]
\centering
\small
\setlength{\tabcolsep}{5pt}
\begin{tabular}{@{}lrrr@{}}
\toprule
instance (target) & flips only & $m{=}1$ & ours \\
\midrule
$abc \bmod x^4$ (14) & 6/20 & 20/20 & 20/20 \\
$abc \bmod x^5$ (22) & 3/20 & 20/20 & 20/20 \\
$abc \bmod x^6$ (32) & 0/20 & 10/20 & 17/20 \\
$abcd \bmod x^4$ (25) & 12/20 & 20/20 & 20/20 \\
$abcd \bmod x^5$ (43) & 0/20 & 20/20 & 20/20 \\
five-cycle (31) & 20/20 & 20/20 & 20/20 \\
\bottomrule
\end{tabular}

\caption{Walks without plus moves stall. Walks (of 20, up to $5\cdot10^8$ steps, from the textbook scheme) that reach the target (in parentheses). Flips only: no plus moves. $m{=}1$: plus-1 moves, larger ones only where no pair allows plus-1. Ours: sizes 1, 2, 3 with weights 40, 40, 20\,\%. Five-cycle: $\mathrm{tr}(A_1\cdots A_5)$ for $2\times2$ matrices.}
\label{tab:bench-kway}
\end{table}

\begin{table}[t]
\centering
\small
\setlength{\tabcolsep}{5pt}
\begin{tabular}{@{}lrr@{}}
\toprule
plus moves & $abcdef\bmod x^5$ & $abcdefg\bmod x^5$ \\
\midrule
plus-1 only & 113, 113, 113 & 177, 179, 179 \\
sizes 1--3 & 113, 113, 113 & 178, 179, 180 \\
all sizes & 116, 117, 118 & 180, 182, 182 \\
\bottomrule
\end{tabular}
\caption{Plus moves of different sizes for six and seven polynomials ($K=7$ and 8): best length after one hour on a GPU (4096 walks, from the textbook schemes with 210 and 330 terms), one entry per seed. Plus-1 only: no other size is ever tried. Sizes 1--3: weights 40, 40, 20\,\%. All sizes: equal weights for sizes 1 to $K-2$.}
\label{tab:plus-size}
\end{table}

\section{Proof of the Connectivity Lemma}
\label{sec:proofs}

\def\lemconn{\ref{lem:connected}}
This appendix proves Lemma~\ref{lem:connected}, restated below.
Lemma~\ref{lem:splitmerge} proves the same statement when splits are allowed; this is step~(1) of the overview in Section~\ref{sec:theory}.
The proof of Lemma~\lemconn{} then builds every split and every pair from the walk's moves, steps (2) to (4) of the overview.

\paragraph{Notation.}
Greek letters denote terms, lowercase Latin letters factors, and $p,q,r,s$ positions.
Position $q$ of a tensor of order $K$ has the space $V_q=\FF^{d_q}$ of bit strings of length $d_q$, its \emph{dimension}.
A \emph{term} is $\tau=(\tau_1,\dots,\tau_K)$ with every factor $\tau_q\in V_q$ nonzero; it stands for $\tau_1\tensor\dots\tensor\tau_K$.
When one position $p$ matters we write $\tau=(f,R)$ with $f=\tau_p$ and $R$ the other factors, and $\tau[p{:=}g]$ is $\tau$ with its factor at $p$ replaced by $g$.
$D(\tau,\sigma)$ is the set of positions where $\tau$ and $\sigma$ differ.
A \emph{scheme} for $T$ is a finite multiset of terms whose sum is $T$; equal terms may occur more than once, and $S+2\rho$ is $S$ with two more copies of $\rho$.
$T$ is \emph{concise} if for every position $p$ the flattening $T_{(p)}$, the $0/1$ matrix with a row for each index of $V_p$ and a column for each choice of the indices at all other positions, has matrix rank $d_p$.
We write $S\Rightarrow S'$ if a finite sequence of moves leads from $S$ to $S'$; the schemes on the way may be longer than both.
Each of the following moves keeps the sum and creates no zero factor.

\textbf{Split} of $(f,R)$ at $p$ towards $g\notin\{0,f\}$: replace it by $(g,R)$ and $(f+g,R)$.
In an \emph{anchored split} $g$ is the factor at $p$ of another term of the scheme, as in the first step of a plus move.
Splits are not moves of the walk; only Lemma~\ref{lem:splitmerge} uses them.

\textbf{Reduction}: replace $(f,R)$ and $(g,R)$, $f\ne g$, by $(f+g,R)$. \textbf{Cancellation}: remove two equal terms. A \emph{merge} is either.

\textbf{Flip} of $\tau,\sigma$ with $D(\tau,\sigma)=\{q,q'\}$: replace $\tau$ by $\tau[q{:=}\tau_q+\sigma_q]$ and $\sigma$ by $\sigma[q'{:=}\sigma_{q'}+\tau_{q'}]$.

\textbf{Plus-$m$ move} of $\tau,\sigma$ with $|D(\tau,\sigma)|=m+2$: order $D(\tau,\sigma)$ as $p_1,\dots,p_m,q,q'$.
With $\tau^{(0)}=\tau$, for $j=1,\dots,m$ split $\tau^{(j-1)}$ at $p_j$ towards $\sigma_{p_j}$ into $\tau^{(j)}=\tau^{(j-1)}[p_j{:=}\sigma_{p_j}]$ and $\bar\tau^{(j)}=\tau^{(j-1)}[p_j{:=}\tau_{p_j}+\sigma_{p_j}]$; then flip $\tau^{(m)}$ and $\sigma$, which differ exactly at $q$ and $q'$.

\paragraph{Two facts.}
\textbf{(F1) Spanning.} For every scheme $S$ of a concise $T$ and every position $p$, the factors $\tau_p$, $\tau\in S$, span $V_p$.
Indeed $T_{(p)}=\sum_{\tau\in S}\tau_p\,r_\tau^{\top}$, where $r_\tau$ lists the products of the other factors of $\tau$, so every column of $T_{(p)}$ is a sum of factors $\tau_p$, and the columns span $V_p$.

\textbf{(F2) A flip is undone by the same flip.} After a flip, $\tau'=\tau[q{:=}\tau_q+\sigma_q]$ and $\sigma'=\sigma[q'{:=}\sigma_{q'}+\tau_{q'}]$ differ exactly at $q$ and $q'$, and flipping them in the same roles gives $\tau'[q{:=}\tau'_q+\sigma'_q]=\tau$ and $\sigma'[q'{:=}\sigma'_{q'}+\tau'_{q'}]=\sigma$.

\begin{lemmarestated}[Connectivity, restated]
Let $T$ be a concise tensor of order $K$ over $\FF$ in which at least three positions have dimension at least 2.
For any two schemes $S,S'$ for $T$, $S\Rightarrow S'$ by flips, merges and plus-$m$ moves with $1\le m\le K-2$.
\end{lemmarestated}

The proof follows the path of the next lemma, which allows anchored splits, and builds each split it needs from the moves.

\begin{lemma}
\label{lem:splitmerge}
Let $T$ be a concise tensor of order $K$ over $\FF$ with at least two 1-cells.
For any two schemes $S,S'$ for $T$, $S\Rightarrow S'$ by anchored splits and merges.
\end{lemma}

\begin{proof}
\emph{Step 1: any split.}
Let $\tau=(f,R)\in S$, a position $p$ and $x\notin\{0,f\}$.
We show that anchored splits and reductions turn $S$ into $S-\tau+(x,R)+(f+x,R)$.
Let $W$ be the span of the factors at $p$ of the terms of $S$ other than $\tau$.
By (F1), $W+\langle f\rangle=V_p$, so $x\in W$ or $f+x\in W$; the result is symmetric in $x$ and $f+x$, so let $x\in W$.
Write $x=g_1+\dots+g_\ell$ with linearly independent factors $g_j$ of terms other than $\tau$.
If $f=\sum_{j\in A}g_j$ for a set $A$, then $\emptyset\ne A\ne\{1,\dots,\ell\}$ because $f\ne0$ and $f\ne x$; number the $g_j$ so that $1\notin A$.
Split $\tau$ towards $g_1$ into $(g_1,R)$ and $(f+g_1,R)$.
For $j=2,\dots,\ell$, with $h_{j-1}=g_1+\dots+g_{j-1}$, split $(f+h_{j-1},R)$ towards $g_j$ and reduce $(h_{j-1},R)$ with $(g_j,R)$ to $(h_j,R)$.
Every split is allowed, since $f\ne h_j$ for all $j$ (the set $\{1,\dots,j\}$ contains $1\notin A$), and every reduction, since $h_{j-1}\ne g_j$ by independence.
At the end $(x,R)$ and $(f+x,R)$ remain, and no other term has changed.

\emph{Step 2: to the textbook scheme.}
While some factor $\tau_p$ has at least two 1-bits, pick one of them, $e$, and split $\tau$ into $(e,R)$ and $(\tau_p+e,R)$ by Step 1.
The number $\sum_{\tau}(\prod_q|\tau_q|-1)$, where $|\cdot|$ counts 1-bits, drops by one with each such split, so eventually every factor has a single 1 and every term is a single cell.
Cancel equal terms in pairs.
What remains are distinct cells adding up to $T$, that is, the 1-cells of $T$: the textbook scheme $\Theta$.
So $S\Rightarrow\Theta$ for every scheme $S$, by splits and cancellations.

\emph{Step 3: every move can be undone.}
Let $S_1$ arise from $S_0$ by one split or one merge; we show $S_1\Rightarrow S_0$.
A split is undone by reducing its two pieces.
A reduction of $(f,R),(g,R)$ is undone by the split of $(f+g,R)$ into $(f,R)$ and $(g,R)$ of Step 1 ($f\notin\{0,f+g\}$).
A cancellation of two copies of $\rho$ is undone by creating two copies of $\rho$, as follows.
$S_1$ is not empty, since $T\ne0$, and some position $p$ has $d_p\ge2$, since otherwise $T$ would have at most one 1-cell.
Take $\tau=(f,R)\in S_1$ and $e\in V_p\setminus\{0,f\}$.
By Step 1, split $\tau$ into $(e,R)$ and $(f+e,R)$, and then $(f+e,R)$ into $(f,R)$ and $(e,R)$: two copies of $(e,R)$ have been added.
A pair of copies of $\psi$ becomes a pair of copies of $\psi[q{:=}x]$, for $x\notin\{0,\psi_q\}$, if one copy is split into $\psi[q{:=}x]$ and $\psi[q{:=}\psi_q+x]$ (Step 1) and the second piece is reduced with the other copy.
Changing the positions one after the other turns the pair of $(e,R)$ into a pair of $\rho$.

\emph{Conclusion.} By Step 2, $S\Rightarrow\Theta$ and $S'\Rightarrow\Theta$; undoing the second sequence move by move (Step 3) gives $\Theta\Rightarrow S'$, hence $S\Rightarrow S'$.
\end{proof}

\begin{proof}[Proof of Lemma~\lemconn]
Call $\tau$ and $\sigma$ \emph{far} if $|D(\tau,\sigma)|\ge3$; then their plus-$m$ move with $m=|D(\tau,\sigma)|-2$ exists, and $1\le m\le K-2$.
Steps 1 to 5 hold for every scheme $S$ for $T$.

\emph{Step 1: a split towards a far term.}
Let $\tau,\sigma\in S$ be far and $p\in D(\tau,\sigma)$.
Make the plus move of $\tau,\sigma$ with $p_1=p$, and then the same flip again, which undoes the flip (F2).
The terms $\tau^{(m)}$ and $\bar\tau^{(m)}$ differ only at $p_m$ and reduce to $\tau^{(m-1)}$; continuing down to $j=2$ leaves $\tau^{(1)}=\tau[p{:=}\sigma_p]$ and $\bar\tau^{(1)}=\tau[p{:=}\tau_p+\sigma_p]$ in place of $\tau$, and every other term unchanged.

\emph{Step 2: pairs.}
Let $\mathcal R(S)$ be the set of terms $\rho$ with $S\Rightarrow S+2\rho$.
Moves that lead from $S$ to $S+2\rho$ lead from $S+X$ to $S+X+2\rho$ for any added pairs $X$, so pairs of several members of $\mathcal R(S)$ can be added together, and any pair can be cancelled again.
Two rules enlarge $\mathcal R(S)$.

\textbf{(a)} If $\tau,\sigma\in S\cup\mathcal R(S)$ are far and $p\in D(\tau,\sigma)$, then $\tau[p{:=}\sigma_p]\in\mathcal R(S)$.
Add pairs of those of $\tau,\sigma$ that are not in $S$.
Split $\tau$ towards $\sigma$ at $p$ (Step 1).
The piece $\tau[p{:=}\tau_p+\sigma_p]$ still differs from $\sigma$ at every position of $D(\tau,\sigma)$, so split it towards $\sigma$ at $p$ as well; its pieces are $\tau[p{:=}\sigma_p]$ and $\tau$.
Altogether two copies of $\tau[p{:=}\sigma_p]$ have been added; cancel the auxiliary pairs.

\textbf{(b)} If $\tau\in\mathcal R(S)$ and $\sigma\in S\cup\mathcal R(S)$ are far and $p\in D(\tau,\sigma)$, then $\tau[p{:=}\tau_p+\sigma_p]\in\mathcal R(S)$.
Add a pair of $\tau$ (and of $\sigma$ if needed), split one copy of $\tau$ towards $\sigma$ at $p$, and reduce the piece $\tau[p{:=}\sigma_p]$ with the other copy of $\tau$; two copies of $\tau[p{:=}\tau_p+\sigma_p]$ remain.

\emph{Step 3: a far pair.}
Suppose $S$ has no far pair.
If all terms agreed outside one position $q$, then $T=(\sum_{\tau\in S}\tau_q)\tensor R$ for their common other factors $R$, and the flattening at a second position of dimension at least 2 would have matrix rank 1, against conciseness.
If no two terms differed in exactly two positions, every two would differ in at most one, and all at the same one, which was just excluded: if $\tau,\sigma$ differ only at $p$ and $\tau,\zeta$ only at $p'\ne p$, then $\sigma,\zeta$ differ at $p$ and $p'$.
So two terms $\tau,\sigma$ differ exactly at two positions $q,q'$.
Take a position $r\notin\{q,q'\}$ of dimension at least 2; by (F1) some term $\zeta$ has $\zeta_r\ne\tau_r=\sigma_r$.
As $\zeta$ differs from $\tau$ and from $\sigma$ in at most two positions, one of them $r$, and must differ from $\tau$ or from $\sigma$ at $q$ and at $q'$, we may name $\tau,\sigma$ so that $\zeta=\tau[q{:=}\sigma_q][r{:=}\zeta_r]$, agreeing with $\tau$ at $q'$ and with $\sigma$ at $q$.
Flip $\tau,\sigma$ to $\tau[q'{:=}\tau_{q'}+\sigma_{q'}]$ and $\sigma[q{:=}\sigma_q+\tau_q]$; the first differs from $\zeta$ at $q$, $q'$ and $r$.
Call the result $S_f$.
It has a far pair, so Steps 4 and 5 give $S_f\Rightarrow S_f+2\rho$ for every term $\rho$, and flipping back (F2) gives $S\Rightarrow S+2\rho$.

\emph{Step 4: the box.}
Let $\mu,\nu$ be a far pair of $S$, $D=D(\mu,\nu)$ and $n=|D|\ge3$.
At each $q\in D$ the three factors $\mu_q$, $\nu_q$, $\mu_q+\nu_q$ are nonzero and distinct, and the sum of any two of them is the third.
The \emph{box} is the set of terms with one of these three factors at each $q\in D$ and $\mu_q=\nu_q$ elsewhere.
Two box terms differ only inside $D$, so they are far if they differ in at least three positions.

\textbf{The cube.} Call a box term \emph{binary} if all its factors in $D$ are $\mu_q$ or $\nu_q$, and let $\bar\xi$ swap $\mu_q$ and $\nu_q$ at every $q\in D$ in the binary term $\xi$.
Let $Q$ be the set of binary $\xi$ with $\xi,\bar\xi\in S\cup\mathcal R(S)$; $\mu\in Q$, since $\bar\mu=\nu$.
For $\xi\in Q$ and $p\in D$, $\xi$ and $\bar\xi$ differ in $n\ge3$ positions, so (a) puts $\xi[p{:=}\bar\xi_p]$ and $\bar\xi[p{:=}\xi_p]$ into $\mathcal R(S)$; they are each other's swap, so $\xi[p{:=}\bar\xi_p]\in Q$.
Every binary term arises from $\mu$ by single changes, so every binary term is in $Q$, and, being a single change of a member of $Q$, in $\mathcal R(S)$.

\textbf{All of the box.} Let $P$ be the set of box terms $\xi\in\mathcal R(S)$ for which some $\psi\in\mathcal R(S)$ differs from $\xi$ at every $q\in D$; $\mu\in P$ with $\psi=\nu$.
Let $\xi\in P$ with such a $\psi$, $p\in D$ and $a\ne\xi_p$ one of the three factors.
Then $\xi[p{:=}a]\in\mathcal R(S)$, by (a) if $a=\psi_p$ and by (b) otherwise.
It lies in $P$: if $a\ne\psi_p$ the term $\psi$ still differs from it everywhere; if $a=\psi_p$, the term $\psi[p{:=}b]$ with $b$ the third factor does, and it is in $\mathcal R(S)$ by (b) with the roles of $\xi$ and $\psi$ exchanged.
Every box term arises from $\mu$ by single changes, so the box lies in $P\subseteq\mathcal R(S)$.

\emph{Step 5: every term.}
Keep sets $L_q\subseteq V_q\setminus\{0\}$ such that every term $\rho$ with $\rho_q\in L_q$ for all $q$, called \emph{admissible}, lies in $\mathcal R(S)$.
By Step 4 we may start with the three factors at each $q\in D$ and $L_q=\{\mu_q\}$ elsewhere, so at every $q\in D$ an admissible term may take any of at least three factors.

\textbf{(i)} If $\zeta\in S$ and $\zeta_p\notin L_p$, then $\zeta_p$ may be added to $L_p$.
Let $\rho$ be admissible; we show $\rho[p{:=}\zeta_p]\in\mathcal R(S)$.
Choose two positions $r,r'\in D\setminus\{p\}$ and an admissible $\rho'$ that agrees with $\rho$ outside $\{r,r'\}$ and has $\rho'_r\ne\zeta_r$ and $\rho'_{r'}\ne\zeta_{r'}$.
Then $\rho'$ and $\zeta$ differ at $p$, $r$ and $r'$, so $\psi=\rho'[p{:=}\zeta_p]\in\mathcal R(S)$ by (a).
If $\psi_q\ne\rho_q$ for some $q\in\{r,r'\}$, take an admissible $\sigma$ with $\sigma_q=\rho_q$ and $\sigma_s\ne\psi_s$ at some $s\in D\setminus\{p,q\}$; $\sigma$ differs from $\psi$ at $p$ (as $\zeta_p\notin L_p$), at $q$ and at $s$, so (a) sets $\psi_q$ to $\rho_q$.
After at most two such changes $\psi=\rho[p{:=}\zeta_p]$.

\textbf{(ii)} If $a\ne b$ are in $L_p$, then $a+b$ may be added to $L_p$.
For admissible $\rho$, $\xi=\rho[p{:=}a]\in\mathcal R(S)$; an admissible $\sigma$ with $\sigma_p=b$ that differs from $\xi$ at two positions of $D\setminus\{p\}$ is far from $\xi$, and (b) gives $\xi[p{:=}a+b]$.

By (i) and (ii), each $L_p\cup\{0\}$ grows to a subspace that contains every factor $\zeta_p$, $\zeta\in S$, hence by (F1) to $V_p$.
So every term lies in $\mathcal R(S)$.

\emph{Step 6: the path.}
Step 2 of the proof of Lemma~\ref{lem:splitmerge} leads from $S$ to $\Theta$, and from $S'$ to $\Theta$, by splits and cancellations.
A split of $(f,R)$ into $(x,R)$ and $(f+x,R)$ is made by creating a pair of $(x,R)$ (Steps 3 to 5) and reducing $(f,R)$ with one copy, so $S\Rightarrow\Theta$ by the moves.
Read backwards, the path from $S'$ consists of reductions of the two pieces of each split and of the creation of a pair for each cancellation, and Steps 3 to 5 apply to every scheme on it, so $\Theta\Rightarrow S'$ and $S\Rightarrow S'$.
\end{proof}

The steps were also checked by computer: the box of Step 4 for $n=3,\dots,6$; the closure of rules (a) and (b) on the schemes of seven small tensors of orders 3 and 4, which gives a pair of every term; and the connectivity of all schemes of up to four terms, through schemes of up to seven, for five small tensors.

Two positions of dimension at least 2 are not enough: for the $2\times2$ identity matrix written as a $2\times2\times1$ tensor every two terms share the last factor, no plus move applies, and longer schemes are never reached.

\section{Start Constructions and Chinese-Remainder Pieces}
\label{sec:starts}

This section backs the column \emph{start} of Table~\ref{tab:kway}, the column \emph{construction} of Table~\ref{tab:full}, and the paragraphs \emph{Exact ranks and known values} and \emph{Beyond $\GF2$} of Section~\ref{sec:results}.

\paragraph{Starts.}
For $N\ge8$ the walks for $abc\bmod x^N$ start from a split of each input into a low part with $k$ coefficients and a high part, $a=a_{\mathrm{lo}}+x^ka_{\mathrm{hi}}$, with $2k\ge N$.
Every product that contains two high parts is a multiple of $x^{2k}$ and vanishes modulo $x^N$, so
\begin{multline*}
abc\bmod x^N=\big(a_{\mathrm{lo}}b_{\mathrm{lo}}c_{\mathrm{lo}}\bmod x^N\big)\\+x^k\big((a_{\mathrm{hi}}b_{\mathrm{lo}}c_{\mathrm{lo}}+a_{\mathrm{lo}}b_{\mathrm{hi}}c_{\mathrm{lo}}+a_{\mathrm{lo}}b_{\mathrm{lo}}c_{\mathrm{hi}})\bmod x^{N-k}\big).
\end{multline*}
The start joins a scheme for the full product of three polynomials with $k$ coefficients, without the terms that feed only dropped outputs, and three schemes for $abc\bmod x^{N-k}$; for $N=10$ and $k=6$ this is $54+3\cdot14=96$ terms.
The walks go 4 to 10 terms below these starts.
Products of three and four elements of small two-variable algebras, polynomials in $x$ and $y$ cut off at fixed degrees, drop by a sixth to a half.
The chains of t-arrays start from Kronecker products of a scheme for a chain of ordinary matrices and a scheme for the product of the tubes: for three $2\times2$ arrays the 16-term textbook scheme for three $2\times2$ matrices and the 4-term scheme for three tubes give 64 terms.
From there the chain of three $2\times2$ t-arrays drops to 52, and the chain of three $3\times3$ t-arrays from $81\cdot4=324$ to 285.
With tubes of length 4 the $2\times2$ chain drops from $16\cdot14=224$ to 212: a product of three such tubes is $abc\bmod(x+1)^4$, which has the 14-term scheme of $abc\bmod x^4$.
A $4\times4$ t-array is a $2\times2$ matrix of $2\times2$ t-arrays, so its chain starts from $16\cdot52=832$, and the chain of four $2\times2$ t-arrays from the 31-term scheme for four $2\times2$ matrices and the 5-term scheme for four tubes, $31\cdot5=155$.

\paragraph{Full product of three polynomials.}
The Chinese-remainder construction of Section~\ref{sec:primer}{} carries over to three inputs: each remainder is now a small three-input product, for which we take our best schemes, most of them found by the walks.
For $N=5$ the product has 13 coefficients, and the construction uses the remainders modulo $x^2$, $(x+1)^4$, $x^2+x+1$ and $x^3+x+1$ and the top two coefficients, of degrees $2+4+2+3+2=13$.
The pieces are $abc\bmod x^2$ with 4 terms, $abc\bmod x^4$ with 14 (modulo $(x+1)^4$ it is the same product after substituting $x+1$ for $x$), the products of three elements of $\GF4$ and of $\GF8$ with 6 and 13 terms, and 4 terms for the top coefficients, 41 in all.
For $N=6,\dots,9$ the cheapest choice among the same kinds of pieces, now also $\GF{16}$ and the remainder modulo $(x^2+x+1)^2$, gives 54, 69, 86 and 105 terms, and the recursion of the 105-term scheme has exponent 2.12; a walk started from the 41-term scheme reaches 40.

\paragraph{The rank of products in $\FF[x]/(x^2+1)$.}\label{par:tube-rank}
For products of $k$ elements of $\FF[x]/(x^2+1)$ the rank is at least $k+1$.
With $y=x+1$ the algebra is $\FF[y]/(y^2)$, and the two-element product has rank 3 (Section~\ref{sec:primer}).
In a scheme for $k$ elements some term has a factor $e\,c_0+c_1$, with a bit $e$, in the last element $c=c_0+c_1y$.
Setting $c_1=e\,c_0$ removes that term and makes $c$ a multiple of the unit $1+e\,y$.
The rest is then a scheme for $k-1$ elements, so the rank grows by at least one per element.

\paragraph{Lower bounds by SAT.}\label{par:satbounds}
For a tensor and a number $r$ we ask a SAT solver (CryptoMiniSat) whether a scheme with at most $r$ terms exists: the bits of $r$ terms are the variables, every cell of the tensor gives one XOR constraint over the $r$ products of bits, and the terms are sorted, which loses no scheme.
An unsatisfiable instance proves that the rank is above $r$.
The encoding reproduces the known ranks 6 and 9 of the products of two polynomials with three and four coefficients and 8 of their product modulo $x^4$ (one term fewer is unsatisfiable in each case).
It proves rank 6 for the full product of three linear polynomials and rank 9 for four, and the bounds 12 for five linear polynomials, 11 for three polynomials with three coefficients, 10 for $abc\bmod x^4$ and 11 for $abcd\bmod x^4$; one term more was undecided after 15 minutes.
Restriction carries these bounds to larger products: setting an input to 1 or its top coefficient to 0 turns a scheme into one for the smaller product.

\paragraph{Lifting.}\label{par:lifting}
A scheme over $\FF$ is a list of 0/1 coefficients; a \emph{lift} is a scheme with coefficients in a larger ring that reduces to it modulo 2.
Which lift exists decides where the scheme can be used, and we found three kinds.
\emph{Integer schemes.} For 14 schemes a SAT search finds signs $\pm1$ that make them correct over $\Z$: $abc\bmod x^4$ and $x^5$, $abcd$, $abcde$ and $abcdef\bmod x^4$, four products in two-variable algebras, the full products of three and four linear polynomials, the products of three and four elements of $\FF[x]/(x^2+1)$ (over $\Z$ these are tubes with $x^2=1$, that is, $\Z[x]/(x^2-1)$), and the cycle of five $2\times2$ matrices; the four schemes of proven optimal length are among them.
An integer scheme holds in every commutative ring: integers, reals and floating point (up to rounding), prime fields, and machine words of any length.
Its coefficients are $0$ and $\pm1$, so the linear parts stay additions and subtractions and the cost is the same as over $\FF$.
\emph{A lift to $\Z/2^{64}$.} Here $\Z/2^k$ is arithmetic modulo $2^k$, that is, on $k$-bit words with wrap-around; $\FF$ is the case $k=1$. For our 31-term scheme for $abc\bmod x^6$ no signs exist, but Hensel lifting~\cite{kauers2023flip}, which corrects a scheme one power of 2 at a time by solving a linear system over $\FF$, extends it to $\Z/2^{64}$; we checked the lifted scheme on every cell of the tensor, and the lifting goes on at least to $2^{128}$.
A scheme modulo $2^{64}$ is also a scheme modulo every $2^k$ with $k\le64$, since reducing its coefficients modulo $2^k$ keeps every equation true, so one lift serves every word length up to 64 bits.
The lifted scheme computes $abc\bmod x^6$ correctly whenever arithmetic is modulo $2^k$ with $k\le64$: on unsigned 64-, 32-, 16- or 8-bit machine words with wrap-around, and in secret sharing over $\Z/2^{64}$ or $\Z/2^{32}$, the rings of the arithmetic part of ABY2.0.
Its coefficients are arbitrary 64-bit constants; in secret sharing, multiplying a share by a public constant needs no communication, so only the 31 products cost, but on a plain processor a multiplication by a constant costs about as much as a product.
It does not give a scheme over $\Z$, over odd prime fields or over the reals.
\emph{Lower lifts.} For most other schemes, among them $abc\bmod x^7$ to $x^{14}$, no signs exist and Hensel lifting stops at $\Z/2^2$, $\Z/2^3$ or $\Z/2^4$.
Such a scheme works for 2-, 3- or 4-bit words, which has little use, and the stop proves nothing: another free choice at an earlier step might go further, as $abc\bmod x^5$ shows, where Hensel lifting stops at $\Z/2^2$ although signs make the scheme an integer scheme.
As far as we know these schemes hold only in characteristic 2.

\providecommand{\satpar}{Appendix~\ref{par:satbounds}}
\providecommand{\wpar}{Appendix~\ref{par:tube-rank}}
\section{Reference Values}
\label{sec:refvalues}

The columns \emph{pairwise} and \emph{lower} of the result tables, Tables~\ref{tab:kway} and~\ref{tab:full}, are not found by our search.
They come from published values and from the few rules below; a script recomputes every entry from them (all 45 pairwise entries agree).

\paragraph{Published two-input values.}
Table~\ref{tab:refvalues} lists, over $\FF$, the number $M(n)$ of multiplications for the full product of two polynomials with $n$ coefficients, the number $T(n)$ for their product modulo $x^n$, and lower bounds on the rank of the latter.
For $n=9$ the value 26 is stated for $\mathbb{Z}[x]/(x^9)$~\cite{wang2026lower}; reducing that scheme modulo 2 gives a scheme over $\FF$ with as many terms.
Multiplication in $\GF{4}$, $\GF{8}$ and $\GF{16}$ takes 3, 6 and 9 multiplications~\cite{cenk2009crt}.

\begin{table*}[t]
\centering
\small
\setlength{\tabcolsep}{3pt}
\begin{tabular}{@{}r|rl|rl|rl@{}}
\toprule
$n$ & $M(n)$ & source & $T(n)$ & source & lower & source \\
\midrule
2 & 3 & \cite{karatsuba1962} & 3 & \cite{karatsuba1962} & 3 & $2n-1$~\cite{alder1981} \\
3 & 6 & \cite{montgomery2005} & 5 & \cite{cenk2011trunc} & 5 & $2n-1$~\cite{alder1981} \\
4 & 9 & \cite{montgomery2005} & 8 & \cite{cenk2011trunc} & 8 & SAT \\
5 & 13 & \cite{montgomery2005} & 11 & \cite{cenk2011trunc} & 11 & \cite{covanov2019} \\
6 & 17 & \cite{montgomery2005} & 14 & \cite{cenk2011trunc} & 13 & \cite{wang2026lower} \\
7 & 22 & \cite{montgomery2005} & 18 & \cite{cenk2011trunc} & 16 & \cite{wang2026lower} \\
8 & 26 & \cite{fanhasan2015survey} & 22 & \cite{cenk2011trunc} & 19 & \cite{wang2026lower} \\
9 & 30 & \cite{oseledets2011} & 26 & \cite{wang2026lower}, over $\mathbb{Z}$ & 21 & \cite{wang2026lower} \\
10 & 35 & \cite{fanhasan2015survey} & 31 & \cite{cenk2011trunc} & 24 & \cite{wang2026lower} \\
11 & 39 & \cite{cenk2009crt} & 36 & \cite{cenk2011trunc} & 27 & \cite{wang2026lower} \\
12 & 44 & \cite{cenk2009crt} & 40 & rule (b): $30+2\cdot5$ & 27 & restriction \\
13 & 48 & \cite{cenk2009crt} & 45 & rule (b): $35+2\cdot5$ & 27 & restriction \\
14 & & & 49 & rule (b): $39+2\cdot5$ & 27 & $2n-1$~\cite{alder1981} \\
15 & & & 54 & rule (b): $44+2\cdot5$ & 29 & $2n-1$~\cite{alder1981} \\
16 & & & 58 & rule (b): $48+2\cdot5$ & 31 & $2n-1$~\cite{alder1981} \\
\bottomrule
\end{tabular}
\caption{Two-input values over $\FF$ used in the result tables. $M(n)$: full product of two polynomials with $n$ coefficients. $T(n)$: their product modulo $x^n$. Lower: a lower bound on the rank of the product modulo $x^n$; for $n\le5$ it equals $T(n)$. SAT: one term fewer is unsatisfiable (\satpar). Restriction: the bound for $n=11$ holds for every larger $n$. $2n-1$: the Alder--Strassen bound $2\dim-1$ for the algebra $\FF[x]/(x^n)$~\protect\cite{alder1981}.}
\label{tab:refvalues}
\end{table*}

\paragraph{Rules for the pairwise column.}
\textbf{(a)} \emph{Two inputs at a time.} A product of $k$ inputs is computed by $k-1$ two-input products. For $k$ polynomials modulo $x^N$ each step is a product modulo $x^N$, so the count is $(k-1)\,T(N)$; for example $abcd\bmod x^5$ costs $3\cdot11=33$.

\textbf{(b)}\emph{Splitting}~\cite[Theorem~3.1]{cenk2011trunc}: $T(n_1+n_2)\le M(n_1)+2\,T(n_2)$ for $n_1\ge n_2$, valid over every ring.
Split each input with $n=n_1+n_2$ coefficients into a low part with $n_1$ coefficients and a high part with $n_2$, $a=a_{\mathrm{lo}}+x^{n_1}a_{\mathrm{hi}}$.
Then $ab\bmod x^n=a_{\mathrm{lo}}b_{\mathrm{lo}}+x^{n_1}(a_{\mathrm{lo}}b_{\mathrm{hi}}+a_{\mathrm{hi}}b_{\mathrm{lo}})\bmod x^n$: the low parts need a full product, $M(n_1)$ multiplications; each cross product is needed only modulo $x^{n_2}$, $T(n_2)$ multiplications; and $x^{2n_1}a_{\mathrm{hi}}b_{\mathrm{hi}}$ drops out since $2n_1\ge n$.
With $n_2=3$ and $n_1=9,\dots,13$ this gives $T(12),\dots,T(16)$ in Table~\ref{tab:refvalues}, for example $T(12)\le M(9)+2\,T(3)=30+2\cdot5=40$, so that $abc\bmod x^{12}$, two products modulo $x^{12}$ by rule (a), costs $2\cdot40=80$.

\textbf{(c)}\emph{Unequal lengths.} For a product of $n$ by $m$ coefficients, $n<m$, we take the smallest of padding to $M(m)$, the exact ranks 5 for $2\times3$ and 10 for $3\times5$~\cite{chen2025poly}, and a Chinese-remainder scheme~\cite{cenk2009crt} for the $n+m-1$ output coefficients: remainders modulo $x^d$, $(x+1)^d$ and at infinity to order $d$, each costing $T(d)$, and modulo distinct irreducible polynomials of degree 2, 3 and 4, costing 3, 6 and 9, of total degree $n+m-1$. For $4\times7$ the pieces $x^2$, $(x+1)^2$, $x^2+x+1$, one cubic and infinity to order 1 cost $3+3+3+6+1=16$.

\textbf{(d)}\emph{Full products of $k$ polynomials} use the cheapest order of two-input products, each costing $M$ or rule (c). For three polynomials this is $M(N)$ plus rule (c) for $N$ by $2N-1$ coefficients, for example $9+16=25$ for $N=4$; for four, $2M(N)+M(2N-1)$, for example $2\cdot6+13=25$ for $N=3$. These entries are upper bounds: a better two-input scheme for unequal lengths would lower them.

\textbf{(e)}\emph{t-arrays.} A t-product of $n\times n$ t-arrays is a matrix product with 7, 23 and 47 multiplications for $n=2,3,4$~\cite{strassen1969,laderman1976,fawzi2022alphatensor}, each a product of tubes in $\FF[x]/(x^2+1)$ with 3 (Karatsuba). A chain of three arrays takes two t-products: $2\cdot7\cdot3=42$, $2\cdot23\cdot3=138$ and $2\cdot47\cdot3=282$; four $2\times2$ arrays take $3\cdot21=63$. Tubes of length 4 multiply in $\FF[x]/(x^4+1)=\FF[y]/(y^4)$, $y=x+1$, with $T(4)=8$, so the chain of three $2\times2$ arrays takes $2\cdot7\cdot8=112$. Products of $k$ elements of $\FF[x]/(x^2+1)$ cost $3(k-1)$.

\paragraph{Rules for the lower column.}
Every bound is one of the following, and all are checked by a script.
\emph{Restriction}: setting all inputs of $abc\cdots\bmod x^N$ but two to 1 leaves the product modulo $x^N$, so the lower bound of Table~\ref{tab:refvalues} applies; setting one input to 1 or the top coefficients to 0 carries a SAT bound to a larger product.
\emph{SAT}: the bounds 10, 11 and 12 and the exact ranks 6 and 9 (\satpar).
\emph{$2n-1$}: the Alder--Strassen bound for $\FF[x]/(x^n)$~\cite{alder1981}, carried to more inputs by restriction.
\emph{Outputs}: the full product of $k$ polynomials has $k(N-1)+1$ independent outputs, so its rank is at least that.
\emph{Flattening}: for t-arrays and the cyclic product the largest matrix rank of a flattening, computed over $\FF$ (32, 162, 512, 32 and 64; 16 for the cycle).
\emph{$k+1$}: the rank of products of $k$ elements of $\FF[x]/(x^2+1)$ (\wpar).

\end{document}